# Mapping the interdisciplinary landscape of science: A topic-level investigation of disciplinary knowledge convergence[1]

Zhentao Liang[a,b], Nees Jan van Eck[c], Jin Mao[a,b,*], Gang Li[a,b]

[a] Center for Studies of Information Resources, Wuhan University, Bayi Rd 299, Wuhan 430072, China

[b] School of Information Management, Wuhan University, Bayi Rd 299, Wuhan 430072, China

[c] Centre for Science and Technology Studies, Leiden University, Kolffpad 1, Leiden 2332BN, Netherlands

[*] Corresponding author. Email: maojin@whu.edu.cn

**Abstract:** Interdisciplinarity is a prominent feature of modern science, manifesting in problem-oriented research topics that transcend disciplinary boundaries. However, the interdisciplinary landscape of science and the critical dimension of cross-disciplinary knowledge integration within research topics remain underexplored. This paper addresses these gaps by mapping interdisciplinary research at the topic level across all scientific disciplines from 2000 to 2022. We develop a publication-level discipline classification approach based on semantic representations of publications, and propose a novel citation-based metric, cross-disciplinary citation sufficiency (CCS), to approximate the level of cross-disciplinary knowledge integration. Using 33 million Web of Science publications, we reveal a heterogeneous landscape where disciplinary diversity and knowledge integration do not always align. High-diversity topics occupy the center of the science map, with specialized topics at the periphery. Topics in social sciences and humanities exhibit the highest diversity but the lowest knowledge integration, whereas biomedical and health sciences score high on both. Longitudinally, in our analysis of more than 100,000 research topics, average interdisciplinarity increases in all five main fields, extending earlier findings from studies of selected fields and other units of analysis. Our findings highlight that disciplinary diversity alone does not ensure integrative interdisciplinarity, underscoring the importance of fostering knowledge integration. We also provide science maps as a valuable tool for identifying the interdisciplinary frontiers.

## 1 Introduction

Interdisciplinarity has become a prominent feature of modern science (Gates et al., 2019; Zhou et al., 2022). Interdisciplinary research (IDR), which integrates heterogeneous knowledge from different disciplines to address problems beyond the scope of a single discipline (National Academy of Sciences, 2005), is now central to both scientific practice and policy agendas (Okamura, 2019; Hu et al., 2024). The rise of IDR is largely driven by its potential to deliver novel solutions to complex societal challenges (Siedlok & Hibbert, 2014). Well-known examples such as the Human Genome Project (Olson, 1993), AlphaFold (Jumper et al., 2021), and recent advances in brain-computer interfaces (Musk, 2019) illustrate the power of integrating knowledge from different disciplines. These achievements have also stimulated research on IDR itself, which has become an important research topic in information studies and scientometrics (Yang et al., 2023).

[1] Accepted for publication in *Information Processing & Management*.

Understanding interdisciplinarity requires a clear definition of what constitutes a discipline (Van den Besselaar, 2025). From an epistemological perspective, a discipline is an organizational unit of knowledge that emerges in response to the growing body and complexity of science (Price, 1963; Jones, 2009). Sociologically, a discipline is a specialized scientific community formed by scientists working on shared research questions under a common paradigm (Chubin, 1983; Kuhn, 1962). Disciplines are further formalized through university departments and specialized journals, which serve as a “common address” for their respective scientific communities (Stichweh, 1992). To delineate and represent the disciplinary structure of science, top-down approaches (e.g., journal classification systems) and bottom-up approaches (e.g., unsupervised clustering of research papers) have been proposed (Waltman & Van Eck, 2012; Wang & Waltman, 2016; Thelwall & Pinfield, 2024; Janssens et al., 2009). Despite concerns about the accuracy of journal-based classification systems, they allow for comparability and are therefore still widely used in studies on IDR.

Building on disciplinary classification systems, researchers have focused on the quantitative measurement of interdisciplinarity (Wagner et al., 2011; Laursen et al., 2022). Most studies in the existing literature quantify interdisciplinarity from the perspective of diversity, which includes the variety, balance, and disparity of the disciplinary knowledge involved (Porter & Chubin, 1985; Stirling, 2007; Zhang et al., 2016; Leydesdorff et al., 2019; Leydesdorff & Ivanova, 2021). However, another equally important aspect of interdisciplinarity is often overlooked, namely the degree to which disciplinary knowledge is integrated (Van den Besselaar, 2025; Glänzel & Debackere, 2022). While diversity indicates which disciplines are present, knowledge integration reflects whether and how they interact. Research involving multiple disciplines can therefore be further distinguished as multidisciplinary and interdisciplinary based on the degree of knowledge integration (Glänzel & Debackere, 2022). A few studies have attempted to quantify the knowledge integration aspect using network analysis (Rafols & Meyer, 2010; Wang et al., 2024), but simple network metrics such as density or clustering coefficient cannot fully capture the nuanced process of knowledge integration. More recently, Liu and Rong (2026) used SBERT-based semantic similarity to assess the cross-disciplinary content of papers. Nonetheless, improved measures of knowledge integration at levels beyond individual publications remain underexplored.

Another key consideration is the unit of analysis. Previous studies have examined interdisciplinarity at various levels of aggregation, including individual publications (Gates et al., 2019; Zhou et al., 2022), journals (Zhang et al., 2016; Leydesdorff et al., 2019; Bu et al., 2021), researchers (Liu et al., 2024; Berkes et al., 2024), institutions (Zhang & Leydesdorff, 2021), and research topics (Eykens et al., 2022; Wang et al., 2024). While each of these levels offer unique insights, we argue that research topics provide a more suitable unit of analysis for revealing the interdisciplinary landscape of science. As Gibbons et al. (1994) observed, knowledge production is increasingly problem-oriented and interdisciplinary in nature. Research on contemporary challenges such as climate change and pandemics is driven by societal needs rather than disciplinary agendas. In this context, research topics identified by clustering algorithms could serve as effective proxies for problem-oriented research activities, as they are defined by content similarity rather than disciplinary or institutional boundaries (Sjögårde & Ahlgren, 2018; Eykens et al., 2022).

Recent studies have begun to explore topic-level interdisciplinarity, but most focus on a limited set of disciplines and fields (Eykens et al., 2022; Wang et al., 2024; Kim et al., 2024). While these studies provide valuable insights, they offer only a fragmented view of the broader landscape. More importantly, research attention tends to concentrate on a few well-known interdisciplinary fields, leaving many less prominent areas underexplored. These biases may create blind spots for science policy and hinder the effective allocation of resources to potentially transformative research. A comprehensive study covering all disciplines is therefore needed.

These challenges have persisted despite rapid advances in large-scale science mapping. While researchers have constructed increasingly detailed representations of the global structure of science (Boyack & Klavans, 2014; McGillivray et al., 2022; Kim et al., 2024; Liu et al., 2026), the interdisciplinary landscape, particularly the extent to which knowledge is exchanged across disciplinary boundaries within research topics, remains poorly understood. Meanwhile, existing studies on interdisciplinarity are typically limited to specific fields (Eykens et al., 2022; Wang et al., 2024; Kim et al., 2024), rely on coarse-grained discipline classification, and have primarily focused on disciplinary diversity. Therefore, a comprehensive understanding of the interdisciplinary landscape requires addressing the above issues together: identifying research topics at a validated level of granularity, classifying disciplines at a finer-grained level, and capturing not only diversity but also cross-disciplinary knowledge integration. These components are interdependent, as inaccurate discipline labels distort both diversity and integration measurements, and without validated topic granularity, cross-topic comparisons lack a reliable foundation.

To fill this gap, this study delineates the interdisciplinary landscape of science and its evolution at the topic level. We analyze over 33 million papers indexed in the Web of Science (WoS) between 2000 and 2022, covering all subject categories. In addition to scale and coverage, we also address several critical challenges identified in previous studies:

(1) How can we identify fine-grained research topics to represent problem-oriented research activities?

(2) How can we determine the discipline of individual papers, especially for those published in multidisciplinary venues?

(3) How can we improve the measurement of knowledge integration to provide a more comprehensive view of interdisciplinarity?

By addressing the above challenges, this study contributes to the literature on interdisciplinarity and science mapping in two ways. Theoretically, we establish that disciplinary diversity and knowledge integration are empirically distinct dimensions of interdisciplinarity, and develop a citation-based proxy for the latter, filling an important gap in existing measurement frameworks. Practically, our findings inform both research evaluation and science policy. For evaluation, diversity-based assessments alone may overestimate the interdisciplinary character of research topics where multiple disciplines coexist without substantive knowledge exchange, highlighting the need for dimension-specific indicators. For policy, the resulting science maps offer tools to identify interdisciplinary frontiers and monitor the dynamics of cross-disciplinary knowledge flow at scale. The methodological solutions developed in this study, including benchmark construction, publication-level classification, and the cross-disciplinary citation sufficiency metric, may also serve as a useful toolkit for future IDR studies.

# 2 Methodology

Figure 1 presents the methodological framework of this study. We begin with individual publications and obtain their semantic representations using a fine-tuned SciBERT model. These vector representations form the foundation for addressing the challenges outlined in the previous section. Next, we identify research topics and the disciplines of publications based on these representations. We also propose an improved citation-based proxy for knowledge integration. The interdisciplinarity of research topics is then evaluated by combining the diversity and knowledge integration measurements. Finally, we apply dimensionality reduction and overlay techniques to construct and visualize the interdisciplinary landscape of science and analyze its evolution.

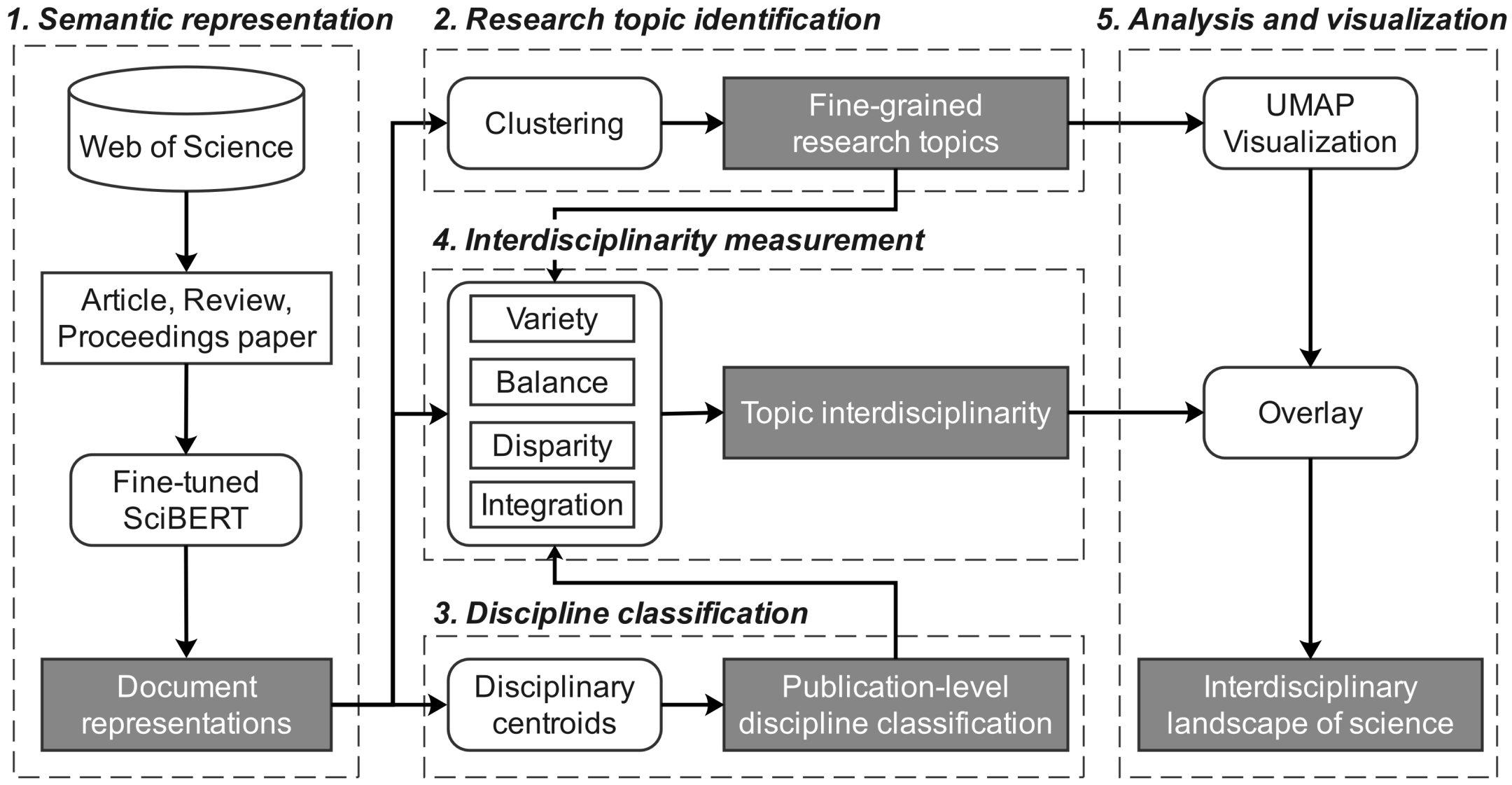

**Figure 1.** Methodological framework.

## 2.1 Data

Our empirical analysis uses WoS, one of the most established bibliographical data sources, known for its broad disciplinary coverage and high data quality (Singh et al., 2021). Specifically, we use the CWTS in-house version of WoS from 2023, which contains more than 80 million publications from 1898 to 2023. Because abstracts are missing for publications before 2000 and coverage for 2023 is incomplete, we focus on articles, reviews, and proceedings papers published between 2000 and 2022. We further restrict the dataset to English-language papers, as our embedding model was trained primarily on English texts. The final dataset for analysis consists of 33,230,001 papers.

## 2.2 Semantic representation of scientific papers

Identifying a paper’s research topic and disciplinary context requires an in-depth understanding of its content. Document representation, which transforms natural language into meaningful vectors, provides a computational approach to achieving this at scale. The quality of these representations significantly impacts the performance of topic identification and discipline classification. Recent studies highlight the success of transformer-based models and contrastive learning (Beltagy et al., 2019; Cohan et al., 2020; Buscaldi et al., 2024). Inspired by these developments, we proposed a scientific document representation model in a previous study (Liang et al., 2026). Our model builds on the well-known SciBERT model (Beltagy et al., 2019) and is further fine-tuned using a contrastive learning framework with citation-importance-aware sampling of citation-linked paper pairs, where importance is assessed from citation location, citation frequency, and self-citation status (Liang et al., 2026). It outperforms competitive baselines in various downstream tasks, including topic classification, clustering, and recommendation (Liang et al., 2026). We therefore adopt this model to generate high-quality semantic representations for all papers in this study.

For each paper in our dataset, we concatenate its title and abstract to construct a combined text. This combined text is then provided as input to the model, and the output is a 768-dimensional vector representation. In the resulting vector space, papers with similar or related content are positioned close to each other, while papers on different topics are farther apart.

Because evidence for the model's performance comes from our previous study (Liang et al., 2026), we conduct two complementary analyses to further validate that the resulting embedding space preserves meaningful relationships between publications in the analyzed dataset. First, we computed pairwise cosine similarities between all discipline centroids (Web of Science subject categories in this study) by averaging the embeddings of related publications. The similarity matrix is visualized as a heatmap in Figure 2, which reveals a clear block-diagonal structure corresponding to five main fields of science[2], suggesting that the embeddings successfully capture the disciplinary proximity among subject categories. Subject categories within the same field exhibit higher similarity than those across different fields. Inter-field similarities also reflect expected disciplinary relationships. For example, biomedical and health sciences (BHS) and life and earth sciences (LES) show higher cross-field similarity, while social science and humanities (SSH) shows lower similarity to all natural science fields. Second, we compared the similarity distributions of citation pairs with those of one million randomly selected non-citing paper pairs (Figure 3). Citation pairs exhibit substantially higher cosine similarity (median = 0.86) than random pairs (median = 0.75), confirming that the embeddings encode meaningful citation-based proximity. These results, together with the extensive downstream evaluation reported in Liang et al. (2026), provide strong evidence that the generated embeddings preserve disciplinary relationships, citation-based proximity, and topic coherence.

[2] The link between SCs and main fields can be found at: https://traditional.leidenranking.com/Content/CWTS%20Leiden%20Ranking%202024%20-%20Main%20fields.xlsx

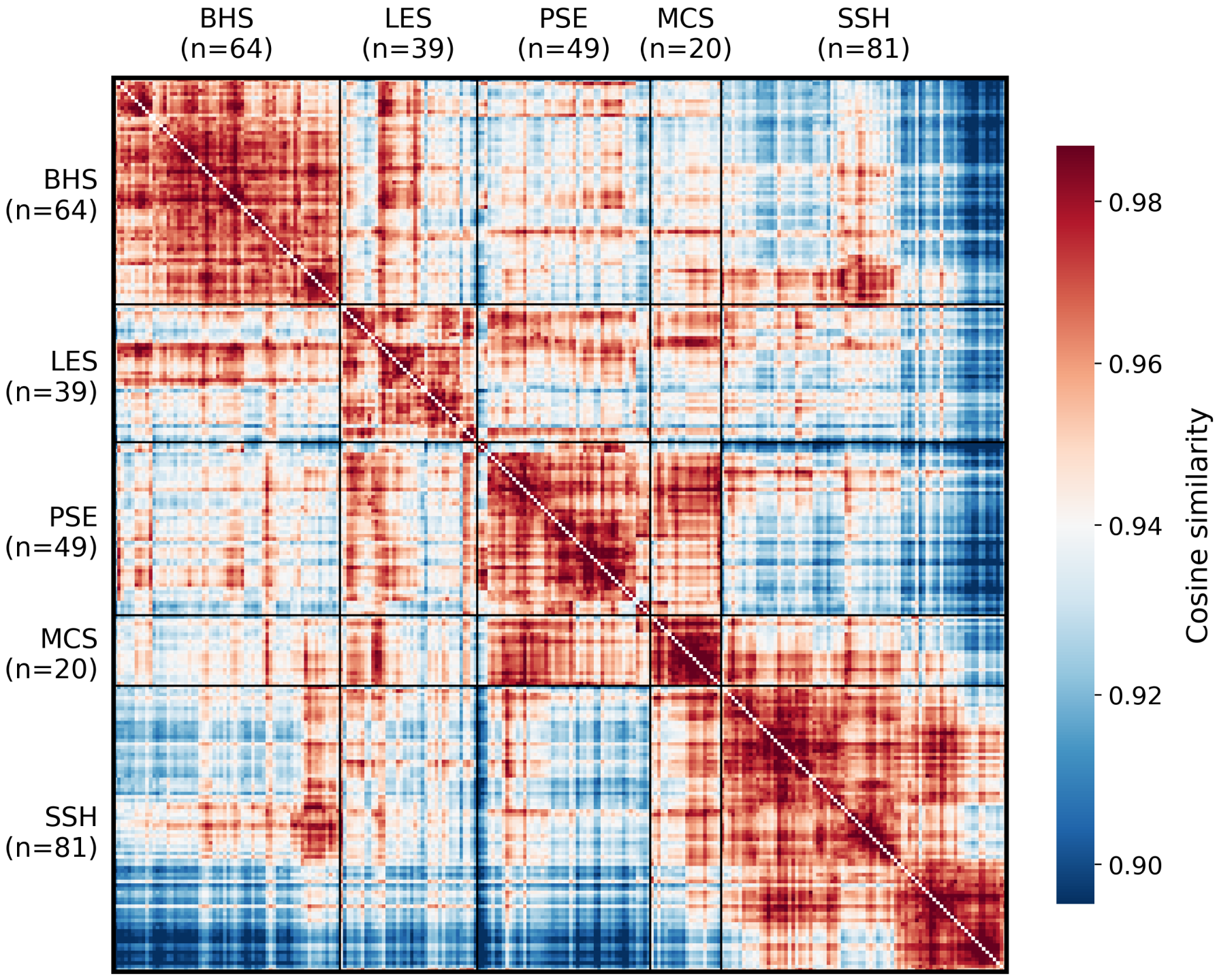

**Figure 2.** Pairwise similarity between subject category centroids in the embedding space, grouped by main field.

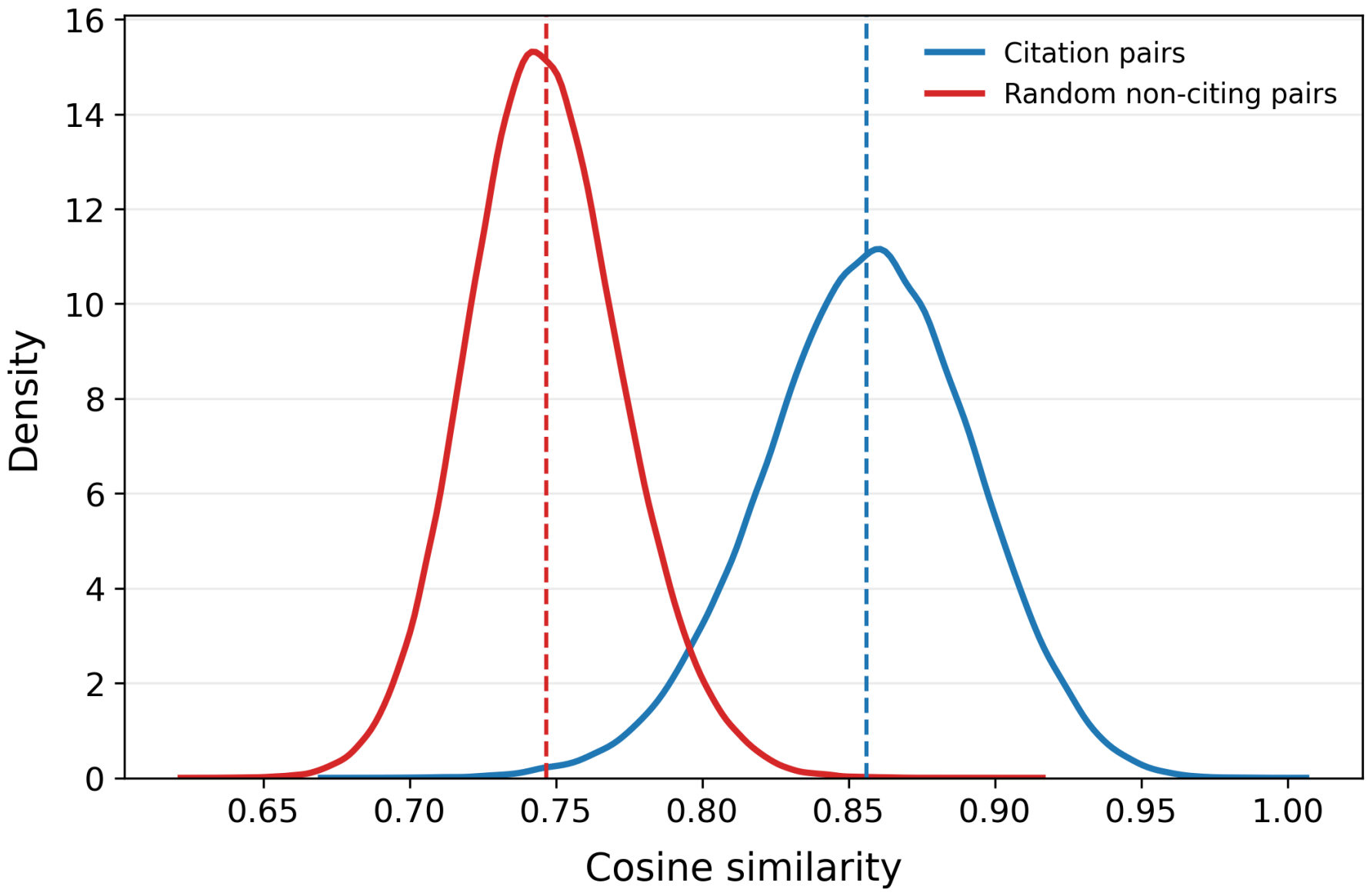

**Figure 3.** Cosine similarity distributions of citation pairs and random non-citing pairs. Dashed lines indicate median values.

## 2.3 Identifying research topics

Although numerous studies have proposed methods to identify and analyze research topics across various fields, there is no clear consensus on the granularity at which topics should be defined (Liang et al., 2021; Lu et al., 2021). Existing studies report large variation in topic size (Van Eck & Waltman, 2017; Boyack, 2017; Urru et al., 2022; Cao et al., 2023). The average topic size ranges from hundreds to tens of thousands of papers, even in the same field. This variability is partly attributable to the lack of annotated datasets that explicitly define research topics and can be used to calibrate the granularity of topic identification algorithms (Sjögårde & Ahlgren, 2018; 2020). In the absence of such benchmark datasets, researchers in practice often rely on internal evaluation measures such as perplexity and modularity to determine the granularity or number of topics. However, these statistical measures are sensitive to the input data and do not necessarily align with human judgment of what constitutes a coherent and interpretable topic.

To address this issue, Klavans and Boyack (2017) and Sjögårde and Ahlgren (2018) proposed using review articles as an external benchmark. The underlying assumption is that a review article can be seen as a synthesis of related studies on the same research topic. Therefore, the set of papers cited by a review can serve as a proxy for a ground-truth topic. The optimal granularity of the topic identification algorithm can be effectively determined by comparing its clustering solutions with the external benchmark. The best clustering solution should not separate the referenced papers of a review or merge papers cited by reviews on different topics.

We adopt this approach and further improve the external benchmark by refining the selection of review articles and the cited references. Specifically, we select meta-analyses as the source for constructing our ground-truth dataset[3]. Unlike traditional narrative reviews, which often include a broader range of references, meta-analyses are systematic reviews that involve a rigorous method to select highly relevant references (Smith, 2024). However, several challenges must be resolved before the collection of meta-analysis reviews can serve as a reliable benchmark, including overlapping topics across reviews, the presence of irrelevant references in reviews, and papers cited by multiple reviews on different topics (see Figure 4a-c). To address these challenges, we implement a three-step filtering process:

(1) *Topic overlap*. If there are multiple meta-analysis reviews on the same topic in the benchmark dataset, the references on this topic are at risk of being split into different clusters. We address this by keeping only the review with the highest impact and discarding others that are highly similar. The similarity between reviews is measured by the cosine similarity of their embeddings, with a threshold of 0.9. As shown in Section 2.2, the cosine similarity of citation pairs in our dataset has a mean of 0.86 and a standard deviation of 0.03. A threshold of 0.90 exceeds this by more than one standard deviation, ensuring that only meta-analyses with highly overlapping topics are merged. We further examine this threshold through a manual evaluation of meta-analysis pairs at different similarity levels, with positive topic-overlap judgments concentrated in the highest-similarity interval, consistent with its use as a conservative near-duplicate filter (Appendix C, Figure C1).

(2) *Irrelevant references*. Although meta-analysis reviews focus on a specific topic, they often contain some general or less relevant papers in their reference list. For example, papers about statistical methods and guidelines are frequently cited. To remove references irrelevant to the focal topic, we measure the similarity between reviews and their references and drop those with a similarity below 0.8. This threshold was determined by the average similarity between meta-analyses and their top 100 most frequently cited references, which are mostly methodological guidelines such as PRISMA and statistical tests, thereby empirically anchoring the boundary between topically relevant and auxiliary references. We also examine this threshold through a manual evaluation of review–reference pairs at different similarity levels, with judgments of topic-specific relevance increasing from zero below 0.80 to 100% for both evaluators from 0.90 onward (Appendix C, Figure C2).

[3] We obtained an initial set of 152,450 meta-analyses by searching for papers containing “meta-analysis” in their titles within our in-house WoS database. Following the practice in Klavans and Boyack (2017) and Sjögårde and Ahlgren (2018), we retained only those meta-analyses for which at least 80% of their references were linked to the 33 million papers included in our analysis. This resulted in a set of 37,222 meta-analyses, which served as the basis for the subsequent filtering.

(3) *Shared references*. In this study, we adopt a non-overlapping clustering algorithm that assigns a paper to a single research topic. However, a paper may be cited by multiple meta-analyses on different topics, creating ambiguity when determining its topic. To solve this, we assign each cited paper exclusively to the review with which it has the highest similarity.

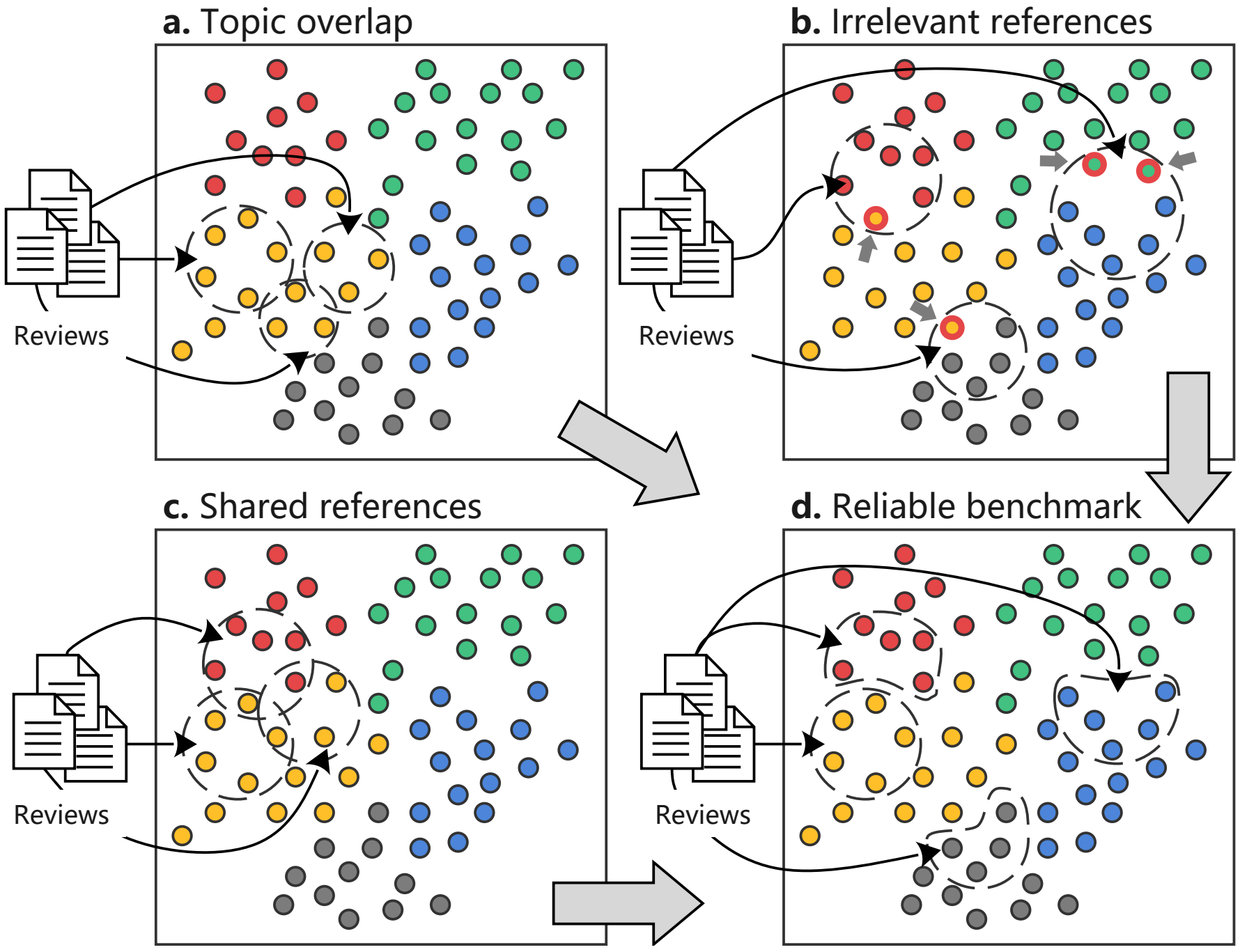

**Figure 4.** Processing meta-analysis review articles to construct a reliable benchmark for topic identification. Subplots (a) – (c) illustrate key challenges in using reviews as ground truth: (a) multiple reviews addressing the same topic, (b) inclusion of irrelevant or general references in reviews, and (c) references shared by reviews on different topics. Subplot (d) shows a reliable benchmark for topic identification after solving these issues. Solid circles represent individual papers, colored by the research topics they belong to, while dotted circles indicate sets of referenced papers associated with each review article.

After applying these steps, the resulting benchmark dataset consists of 440,021 papers referenced in and associated with 10,966 meta-analyses. The unique identifiers of the meta-analyses are used as topic labels for these referenced papers, providing an external ground-truth dataset for evaluating topic identification granularity.

Next, we apply the Leiden algorithm (using the implementation provided by Van Eck, 2023) to the full set of 33 million WoS papers included in our analysis, in order to identify paper clusters at varying levels of granularity. The underlying paper network is constructed by connecting each paper to its 20 most similar papers, following the approach of Waltman et al. (2020). Similarities between papers are computed based on their embedding-based semantic representations. By varying the resolution parameters of the Leiden algorithm, we generate multiple clustering solutions with different granularities.

To evaluate clustering quality, we compare each of the algorithmic clustering solutions produced by the Leiden Algorithm with our benchmark clustering derived from the meta-analyses. Specifically, we evaluate the extent to which papers grouped together in the algorithmic clustering are also referenced together in and associated with the same meta-analysis review. For this purpose, we use the adjusted rand index (ARI), which measures the similarity between two clustering solutions while correcting for agreement expected by chance. The ARI is defined as:

$$\mathrm{ARI} = \frac{\mathrm{RI} - \mathrm{E(RI)}}{\max(\mathrm{RI}) - \mathrm{E(RI)}} \tag{1}$$

where RI is the Rand index, which measures the proportion of agreement between two clustering solutions, and E(RI) is the expected value of the RI under random clustering. The RI itself is calculated as:

$$\mathrm{RI} = \frac{\mathrm{TP} + \mathrm{TN}}{\mathrm{TP} + \mathrm{FP} + \mathrm{TN} + \mathrm{FN}} \tag{2}$$

In this context, true positives (TP) are pairs of papers assigned to the same cluster by the algorithm and are also referenced together in the same meta-analysis in the benchmark. True negatives (TN) are pairs of papers that are placed in different clusters by the algorithm and are also referenced in different meta-analyses. False positives (FP) occur when two papers are clustered together in the algorithmic clustering but are referenced in different meta-analyses. False negatives (FN) occur when two papers are referenced together in the same meta-analysis but are assigned to different clusters by the algorithm.

Higher ARI values indicate greater similarity between the algorithmically generated clustering solution and the benchmark. By systematically searching across a wide range of resolution values, we achieve the highest ARI using a resolution value of 1.2E-4. The corresponding clustering solution partitions the 33 million WoS papers included in our analysis into 101,022 research topics. This level of granularity is consistent with a previous study of a similar scale (Sjögårde & Ahlgren, 2018). Each research topic consists of 329 papers on average, with a minimum of 50 and a maximum of 2,294 papers.

To assess how sensitive this result is to the benchmark construction thresholds, we vary both thresholds from 0.85 to 0.95 in increments of 0.01 and reconstruct the benchmark for each combination. For each reconstructed benchmark, we evaluated the ARI across all resolution parameters. Figure 5 presents the optimal resolution identified under each threshold combination.

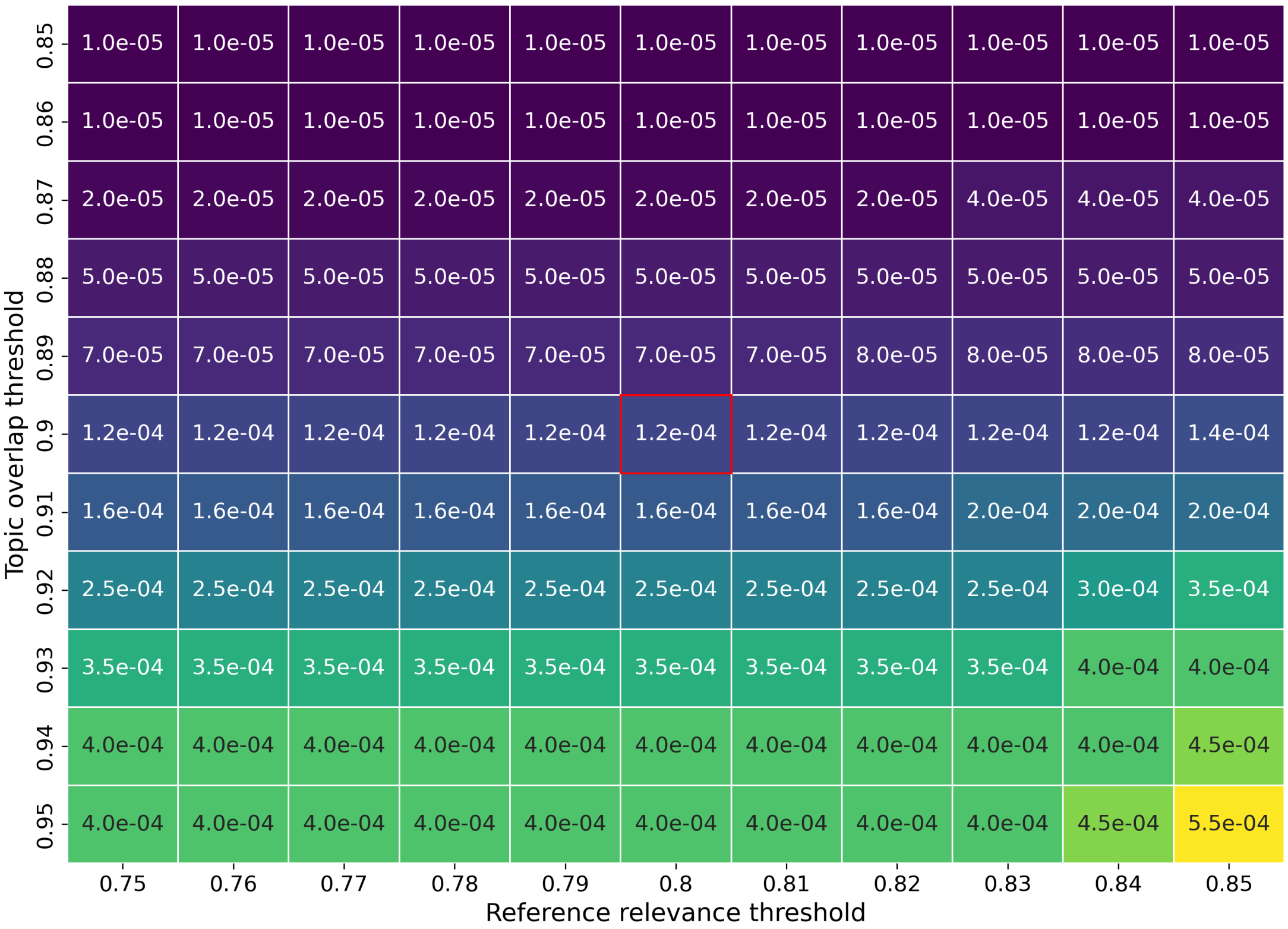

**Figure 5.** Optimal resolution parameter across different benchmark threshold combinations. Rows represent the topic overlap threshold; columns represent the reference relevance threshold. The red box indicates the thresholds used in this study (0.90, 0.80).

It is shown that the reference relevance threshold has minimal impact on the optimal resolution. The optimal values are nearly identical across rows. On the other hand, the topic overlap threshold has a systematic and monotonic effect. This is because the overlap threshold governs how finely the benchmark distinguishes between related research topics. As shown in Figure 3, the cosine similarity of citation pairs in our dataset has a mean and median of 0.86 with a standard deviation of 0.03. Our chosen threshold of 0.90 exceeds this by more than one standard deviation, meaning that two meta-analyses must be more similar than a typical citing-cited pair to be considered redundant. This ensures that only meta-analyses with highly overlapping topics are merged. Lowering the threshold merges meta-analyses addressing related but distinct topics, yielding a coarser benchmark that favors lower-resolution clustering. At the extreme (0.85), only about 1,000 meta-analyses remain. Raising it above 0.90 retains increasingly similar meta-analyses whose reference lists substantially overlap, pushing the optimal resolution toward finer solutions that may split coherent research areas. Our choice of 0.90 was guided by the distributional properties of citation pairs in the dataset and verified through manual inspection of meta-analysis pairs at different similarity levels, rather than optimized over the parameter space.

Finally, to improve interpretability, we use GPT-4 (model ID = gpt-4-0613, temperature = 0, accessed in November 2023) to generate a brief description (no more than 10 words) for each topic based on the titles of its 50 most cited publications, following an approach similar to Van Eck and Waltman (2024). The full prompt is provided in Appendix D. The first author manually reviewed the generated descriptions for several dozen topics in library and information science and computer science, the fields closest to the authors’ expertise, and found them to accurately characterize the underlying publications.

## 2.4 Publication-level discipline classification

The discipline of papers is essential for evaluating interdisciplinarity. Previous studies have mainly relied on journal classification systems to assign individual papers to a discipline, such as WoS subject categories (SCs) and Scopus ASJC codes. Nonetheless, journal-level discipline classifications have been criticized for overlooking the heterogeneity within journals (Milojević, 2020; Zhang et al., 2022). This problem is most prominent for papers published in multidisciplinary journals, such as *Nature*, *Science*, *PNAS*, *PLOS ONE*, *Scientific Reports*, and *Nature Communications*.

In this study, we refine WoS SCs into a publication-level discipline classification system. Our refinement method is straightforward. For journals assigned to a single SC, we retain the journal-level SC label for their publications and use these papers as anchors for constructing the corresponding SC centroids. Next, we calculate the centroid for each SC by averaging the embeddings of papers published in the corresponding single-SC journals. Although these anchor papers are not completely semantically homogeneous, their dispersion around the corresponding centroids is generally limited, and the centroids remain highly stable even when low-similarity papers are removed. For journals with multiple SCs or labeled as “Multidisciplinary Sciences”, we reassign papers to the most appropriate SC, as measured by the cosine similarity between the embedding of the paper and SC centroids (computed from the single-category journals).

Of the 33,230,001 publications in the dataset, 17,263,211 (52.0%) require reclassification: 846,220 (2.5%) from Multidisciplinary Sciences journals that lack specific subject categories, and 16,416,991 (49.4%) from journals assigned to multiple subject categories. This proportion is consistent with Milojević (2020), who reported that approximately half of WoS publications have multiple subject categories. Figure 6 shows the distribution of reclassified multidisciplinary journal publications across subject categories, grouped by main field. Nearly half (48.6%) were assigned to BHS, followed by LES (21.3%), PSE (15.7%), SSH (8.7%), and MCS (5.6%), reflecting the predominance of biomedical research in multidisciplinary venues.

To quantitatively evaluate the reliability of this reclassification, we conducted a blind evaluation following the methodology of Milojević (2020). We first randomly sampled 400 reclassified publications (200 from multidisciplinary journals and 200 from multi-category journals), and two evaluators independently judged each assignment. For each publication, we obtained two independently assigned subject categories: one from our embedding-based method and one from a reference-based voting method analogous to Milojević (2020). The two classifications were presented in randomized order, and each was independently judged as “reasonable” or “unreasonable” based on the publication’s title and abstract, without knowledge of which method produced which result. Across the two evaluators, the mean reasonableness rates were 98.38% for the embedding method and 97.13% for reference-based voting, both comparable to the 92-95% reported by Milojević (2020). Inter-rater agreement was 99.75% (Cohen’s $\kappa = 0.922$) for the embedding method and 97.75% ($\kappa = 0.597$) for reference-based voting. Detailed sample-specific and field-stratified results are reported in Appendix B. In 95.75% of cases, both methods produced reasonable classifications, even when they assigned different subject categories. This suggests that cross-method disagreement at the subject category level reflects inherent ambiguity in fine-grained disciplinary classification rather than methodological inaccuracy. An analysis of the most frequent cross-method discrepancies confirms that disagreements predominantly involve closely related subject categories (e.g., Biochemistry & Molecular Biology vs. Cell Biology; Telecommunications vs. Engineering, Electrical & Electronic), rather than assignments to unrelated disciplines.

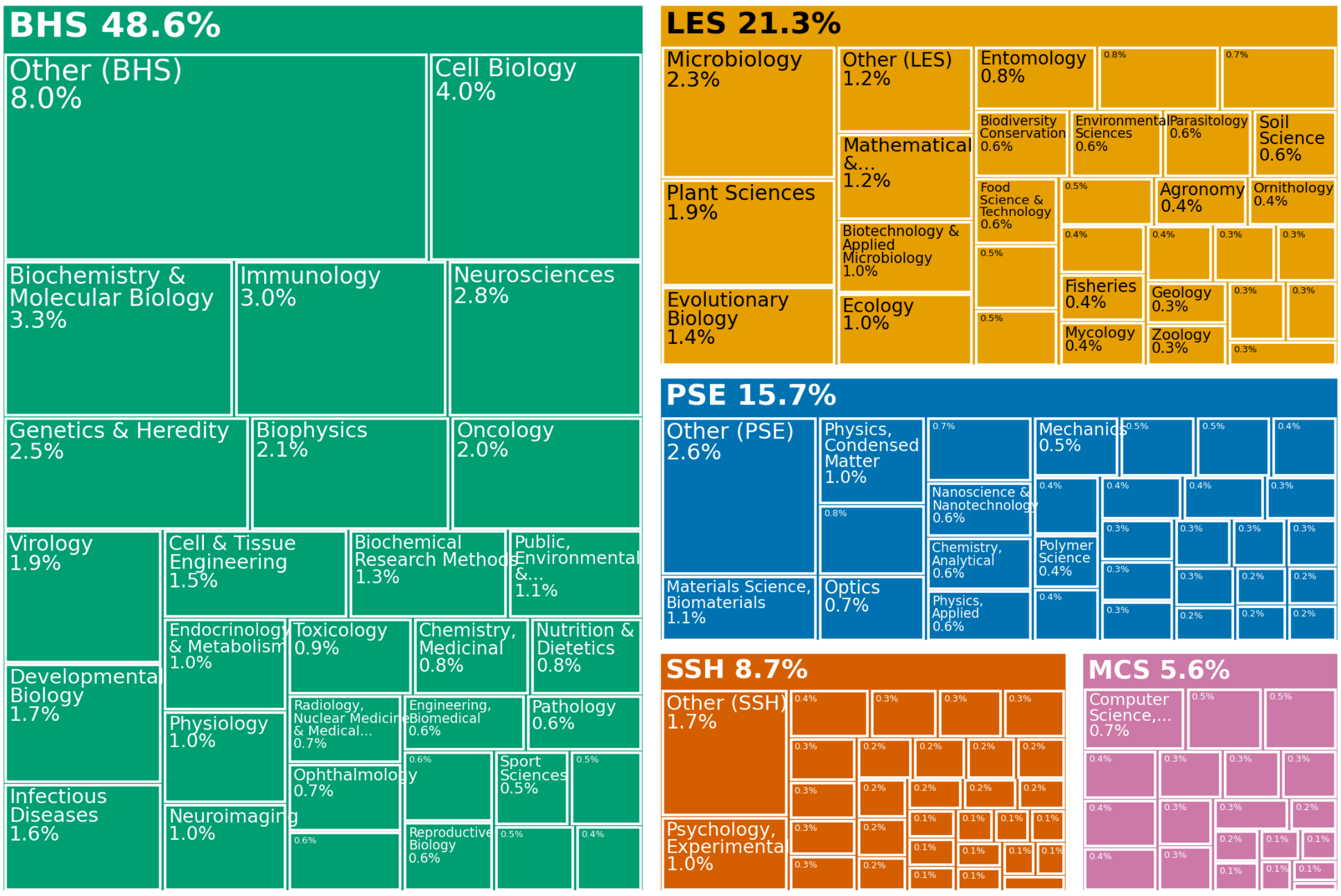

**Figure 6.** Distribution of reclassified publications from Multidisciplinary Sciences journals across Web of Science subject categories, grouped by main field.

## 2.5 Measuring interdisciplinarity

To assess the interdisciplinarity of a research topic, we combine two complementary aspects: disciplinary diversity and knowledge integration.

### *2.5.1 Disciplinary diversity*

For the disciplinary diversity aspect, we follow the widely recognized three-component framework of diversity, which considers variety, balance, and disparity (Stirling, 2007; Leydesdorff et al., 2019). Specifically, discipline variety is measured by the number of distinct SCs, $n$, present in a research topic:

$$\text{Variety}_t = n \tag{3}$$

Balance, reflecting the evenness of disciplinary contributions, is quantified using Shannon’s entropy, normalized by the maximum possible entropy:

$$\text{Balance}_t = \frac{-\sum_{i=1}^{n} p_i \ln(p_i)}{\ln(n)} \tag{4}$$

where $p_i$ is the proportion of papers in SC $i$, and $n$ is the number of SCs. Disparity captures the cognitive distance between disciplines and is calculated as the average cosine distance among the centroids of involved SCs:

$$\text{Disparity}_t = \frac{1}{n(n-1)} \sum_{i=1}^{n-1} \sum_{j=i+1}^{n} \left(1 - \frac{\boldsymbol{v}_i \cdot \boldsymbol{v}_j}{\|\boldsymbol{v}_i\| \|\boldsymbol{v}_j\|}\right) \tag{5}$$

where $v_i$ is the embedding vector of SC $i$ and $\|v_i\|$ denotes the vector norm. The overall diversity score of a research topic is obtained by multiplying these three components:

$$\text{Diversity}_t = \ln(\text{Variety}_t) \times \text{Balance}_t \times \text{Disparity}_t \tag{6}$$

We use separate indicators rather than a composite measure of diversity (e.g., Rao-Stirling diversity and true diversity) because a composite metric may obscure important information about balance (Rousseau, 2018).

### *2.5.2 Cross-disciplinary knowledge integration*

The cross-disciplinary knowledge integration aspect has received far less attention in quantitative studies on IDR. Existing approaches mainly rely on simple structural metrics of disciplinary citation networks, such as density and clustering coefficient (Rafols & Meyer, 2010; Wang et al., 2024). While informative, these measures have notable limitations. First, discipline-level citation networks are coarse-grained and fail to capture paper-level interactions. Second, structural metrics are sensitive to network size. Due to the nature of citation practices, larger citation networks almost always exhibit lower density and clustering coefficients, making comparisons across research topics problematic.

To address these issues, we propose a citation-based indicator, cross-disciplinary citation sufficiency (CCS), as a proxy for the level of knowledge integration within a research topic. The use of citations as a proxy for knowledge flow has a long theoretical tradition in scientometric research, though there is ongoing debate about its interpretation (Aksnes et al., 2019; Shu et al., 2026). The normative theory of citation, rooted in Mertonian sociology of science, views citations as formal acknowledgments of intellectual debt. Citing is a mechanism through which scientists give credit to the prior works that have genuinely influenced their research (Small, 2004; Baldi, 1998). From this perspective, a cross-disciplinary citation signals that knowledge from another discipline has been accessed and utilized, making it a natural proxy for knowledge flow across disciplinary boundaries. By contrast, the constructivist theory of citation emphasizes the rhetorical and strategic dimensions of citing behavior (Tahamtan & Bornmann, 2018). Empirical studies have further demonstrated that citation motivations are heterogeneous. Citations may serve to persuade readers, build authority, or comply with social conventions rather than to reflect genuine intellectual influence (Lyu et al., 2021; Tahamtan & Bornmann, 2019).

The design of CCS draws on both theoretical traditions. It quantifies the extent to which publications in a research topic cite across disciplinary boundaries, relative to their potential to do so. Following the normative view, CCS treats cross-disciplinary citations within a topic as observable proxies of knowledge flow. Meanwhile, it also incorporates a heuristic adjustment informed by the constructivist critique: because a substantial portion of references may serve rhetorical and strategic functions (Teplitskiy et al., 2022), CCS discounts each publication’s reference count by a factor representing an assumed proportion of topically relevant references.

This reduces the risk that the baseline expectation of citation capacity is inflated by references unlikely to reflect knowledge integration. Although this adjustment does not classify each individual citation, its aggregate effect is analogous to filtering out perfunctory references, and the sensitivity analysis confirms that the specific value has minimal impact on the findings (Appendix A). A finer-grained approach would be to classify citation functions using semantic similarity or citation context analysis (Wang et al., 2022), but such methods require full-text data unavailable at the present scale. CCS and content-based approaches are therefore complementary, and their integration is a direction for future research.

It is important to note what CCS can and cannot capture. CCS measures the sufficiency of cross-disciplinary citations among publications on the same research topic. Therefore, it is best understood as a citation-based proxy for within-topic knowledge integration rather than a direct measure of cognitive synthesis or conceptual integration. Three boundaries should be noted. First, CCS captures only within-topic cross-disciplinary citation links, whereas knowledge inputs from publications outside the topic boundary, such as methodological references to statistical or computational tools, fall outside its scope. Second, as discussed above, CCS does not distinguish among citation functions. A substantive theoretical adoption and a perfunctory background reference are weighted equally. Third, CCS cannot detect forms of integration that leave no citation trace, such as adopting conceptual frameworks through informal channels or tacit knowledge transfer.

Formally, CCS is defined as:

$$\mathrm{CCS}_t = \frac{|{E_t}^{\mathrm{cross}}|}{\sum_{p \in P_t} \min(\alpha \cdot |R_p|, |P_{t,Y_p-1}|)} \tag{7}$$

where $|{E_t}^{cross}|$ denotes the number of citation links that connect papers from different disciplines within topic $t$, $P_t$ the set of papers in topic $t$, $p$ a paper in topic $t$, $|R_p|$ the number of references in paper $p$, $\alpha$ the adjustment parameter for relevant references, $Y_p$ the publication year of paper $p$, and $|P_{t,Y_p-1}|$ the number of papers in topic $t$ published before year $Y_p$. The denominator in Equation (7) represents the maximum possible number of citation links that could exist within the topic under realistic constraints. For each paper, this potential is limited by two factors: the number of references it contains and the number of earlier papers on the same topic, since a paper cannot cite future publications. To account for the fact that not all references are highly relevant, the reference count is scaled by the parameter $\alpha$, which we set to 0.5 as a heuristic informed by Teplitskiy et al.’s (2022) finding that 54% of surveyed citations had little or no intellectual influence on the citing authors. This value reflects the assumption that roughly half of a paper’s references are closely related to its topic. A sensitivity analysis across a wide range of this parameter confirms that the findings are robust to its specific value (Appendix A). Taking the minimum of these two values for each paper ensures that the estimate reflects the true upper bound of possible citations. Summing these values across all papers gives the total potential citation capacity for the topic. It is worth noting that papers published in a topic’s first year are retained in the calculation but contribute zero to the denominator because there are no earlier papers in that topic. Topic-level CCS estimates may therefore be sensitive to citation activity in a topic’s founding year. In the annual analysis, topic-years with a zero denominator are assigned a CCS value of zero.

Beyond its theoretical grounding, CCS also addresses a practical limitation of existing structural metrics. As noted above, density and clustering coefficient are sensitive to network size, systematically penalizing larger topics. CCS alleviates this by estimating each publication’s citation potential individually, based on its reference list size and the number of earlier publications available within the topic. The resulting measure reflects how sufficient cross-disciplinary citations are given the actual citation opportunities available, rather than how dense the network is relative to its theoretical maximum (see Table 1 in Section 3.3 for an empirical comparison).

More importantly, CCS also differs conceptually from diversity indicators such as Rao-Stirling Diversity (Rafols & Meyer, 2010) and the DIV framework (Leydesdorff et al., 2019). A topic can exhibit high disciplinary diversity but low CCS, indicating a multidisciplinary configuration where disciplines coexist without substantive citation exchange. This distinction is central to the empirical findings presented in Section 3.

Finally, the interdisciplinarity score of a research topic is calculated as the geometric mean of disciplinary diversity and knowledge integration scores:

$$\text{Interdisciplinarity}_t = \sqrt{\text{Diversity}_t \times \text{CCS}_t} \tag{8}$$

## 2.6 Visualizing the interdisciplinary landscape of science

To visualize the interdisciplinary landscape of science at the topic level, we first construct a base map that presents the conceptual proximity of research topics. As discussed in Section 2.3, research topics are represented by sets of related papers. Following common practice, we obtain the semantic representation of each topic by averaging the embeddings of all papers of that topic. The resulting high-dimensional topic vectors are then projected into a two-dimensional space using uniform manifold approximation and projection (UMAP, Healy & McInnes, 2024). UMAP is an efficient dimensionality reduction technique that preserves the essential structure of high-dimensional data while enabling intuitive visualization. In the resulting base map, semantically similar research topics are positioned closer together, forming clusters that reflect thematic relationships across the scientific landscape.

To analyze interdisciplinarity, we also create overlay maps by coloring research topics in the base map according to their disciplinary diversity, cross-disciplinary knowledge integration, and overall interdisciplinarity scores. These overlays allow us to visually examine patterns of disciplinary knowledge convergence and identify areas where IDR is most prominent.

# 3 Results

In this section, we first present the base map of science at the topic level created using the proposed methodology. Next, we investigate the interdisciplinary characteristics of research topics, including their distribution patterns and temporal evolution[4].

## 3.1 Map of science at the topic level

Figure 7 shows a visualization of the base map of science created using the proposed methodology. Each point in the visualization represents a research topic, where semantically similar topics are positioned closer together. To clarify the structure, topics are colored by the main field of science that accounts for the largest share of papers[5]. Topics from the same main field tend to be positioned in the same region, with biomedical and health sciences (BHS) being the largest main field (35,068 topics), followed by physical sciences and engineering (PSE, 24,714 topics), life and earth sciences (LES, 15,211 topics), mathematics and computer science (MCS, 13,493 topics), and social sciences and humanities (SSH, 12,536 topics). The boundaries between these five main fields of science are not sharply defined but appear rather blurred and intertwined. This map provides an intuitive representation of the global thematic structure of science and offers preliminary evidence on the interdisciplinarity of research topics. In the following subsections, we proceed to more in-depth investigations of topic-level interdisciplinarity and its temporal evolution.

[4] High-resolution science maps are available at https://doi.org/10.5281/zenodo.18227598.

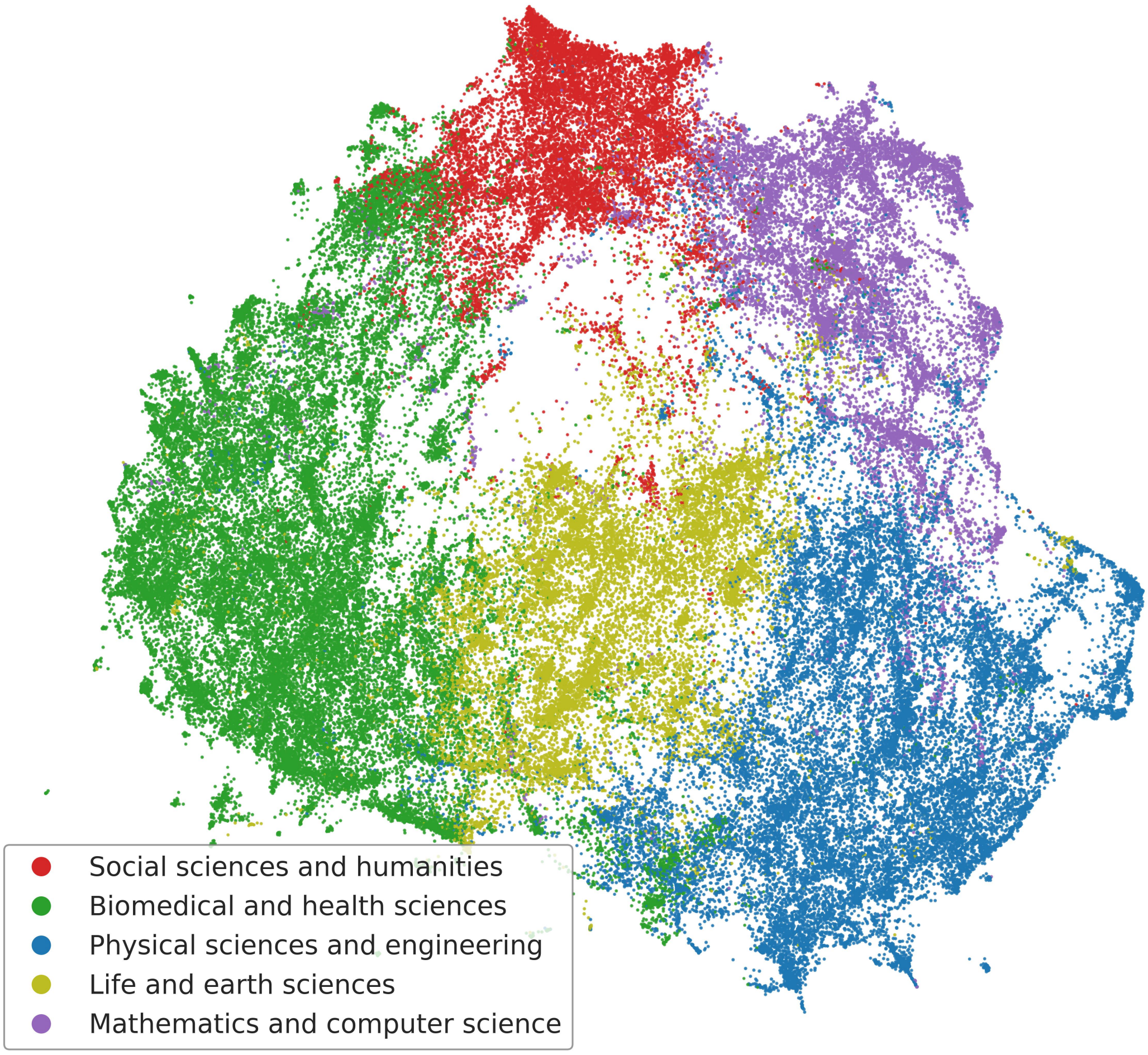

**Figure 7.** Base map showing the structure of science at the topic level. Each point represents a research topic, colored by the main field of science that accounts for the largest proportion of papers in the topic.

[5] The link between SCs and main fields can be found at: https://traditional.leidenranking.com/Content/CWTS%20Leiden%20Ranking%202024%20-%20Main%20fields.xlsx

## 3.2 Patterns of disciplinary diversity

Building upon the base map, we first investigate the disciplinary diversity at the level of research topics. As a fundamental dimension of interdisciplinarity, disciplinary diversity measures the variety, balance, and disparity of the disciplines involved in a research topic.

Figure 8 shows a visualization of the overlay map of disciplinary diversity, where topics with higher scores are colored red, and those with lower scores are colored blue. Discipline diversity is not uniformly distributed across the map but exhibits a core-periphery pattern. Research topics with high diversity tend to be located at the center, while those with low disciplinary diversity are often located at the periphery of the map. This pattern is most evident for research topics in MCS and PSE. It is worth noting that a peripheral location does not imply that these research topics are less important to the scientific community. On the contrary, they represent highly specialized research areas. These topics tend to focus on the foundational questions of a discipline, which often attract fewer interactions with other disciplines and have higher barriers to entry (Vladova et al., 2025). An exception is SSH, where most research topics exhibit high diversity regardless of their position on the map.

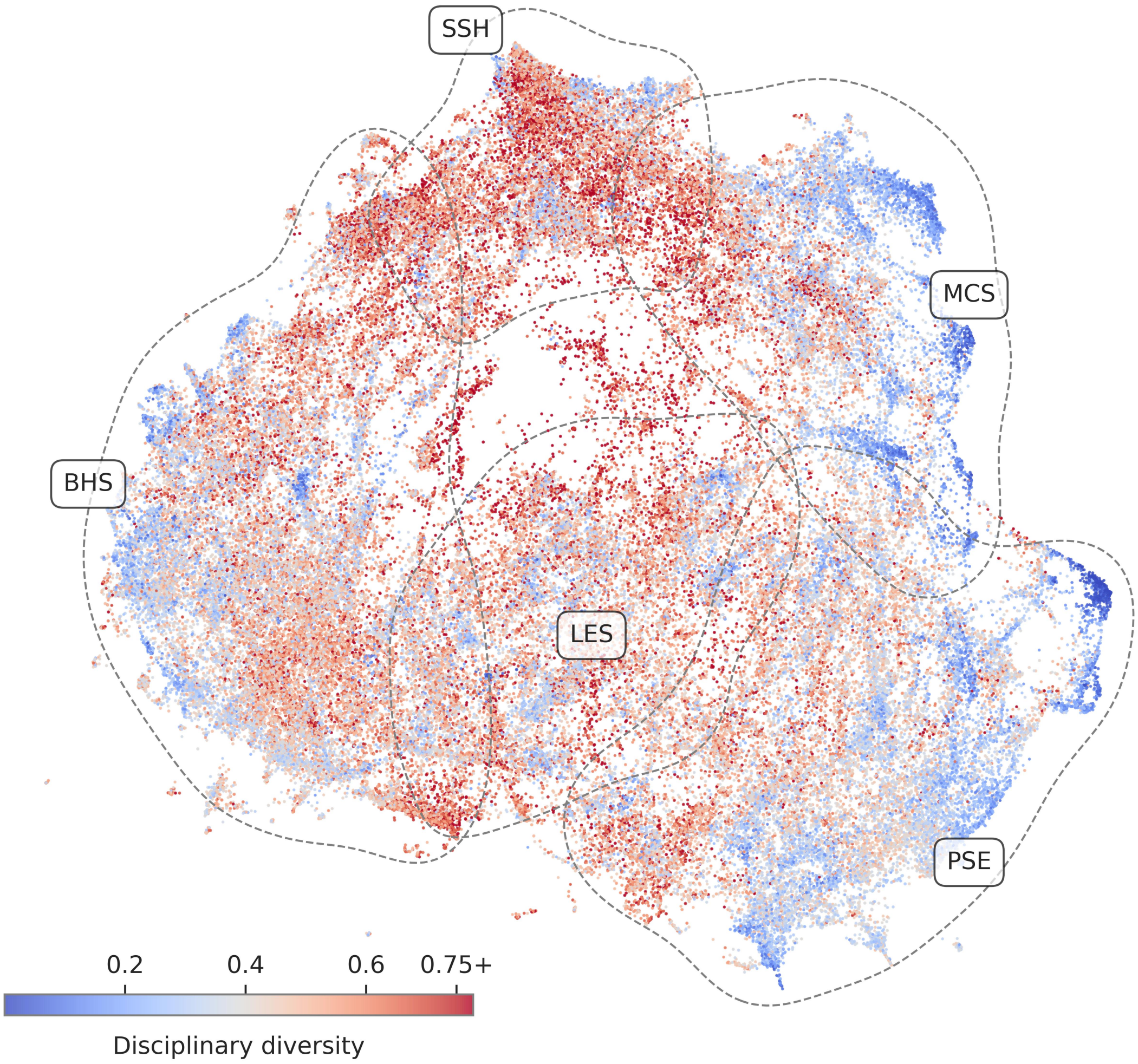

**Figure 8.** Overlay map showing disciplinary diversity at the topic level. Each point represents a research topic, colored by its diversity score. High-diversity topics concentrate in the central region of the map where multiple fields converge, while specialized topics occupy the periphery. Dashed lines delineate the main fields of science.

Figure 9 provides a further comparison of disciplinary diversity across the five main fields of science. It shows that topics in SSH possess the highest disciplinary diversity on average (0.562), well above BHS (0.480) and LES (0.473). PSE (0.394) and MCS (0.387) rank lowest. The high diversity of topics in SSH deserves further discussion. Unlike central topics in other fields, core topics in SSH are more accessible and often resonate with researchers from different backgrounds. For example, research topics like peer review and scientific evaluation, which are central to library and information science (an SSH discipline), also attract scholars from all disciplines who are themselves part of the scholarly communication system (Hirsch, 2005; Siler et al., 2015). Moreover, it is plausible that these topics are relatively easier to enter for researchers from other fields (Becher & Trowler, 2001). Therefore, even SSH topics that are located on the periphery of the global science map can possess high levels of disciplinary diversity. This suggests that SSH acts as a convening force in science, creating common ground for cross-disciplinary engagement. The rise of computational social science studies exemplifies this trend, where societal and humanistic questions are pursued with novel methods from computational sciences (Lazer et al., 2020; Farrell et al., 2025).

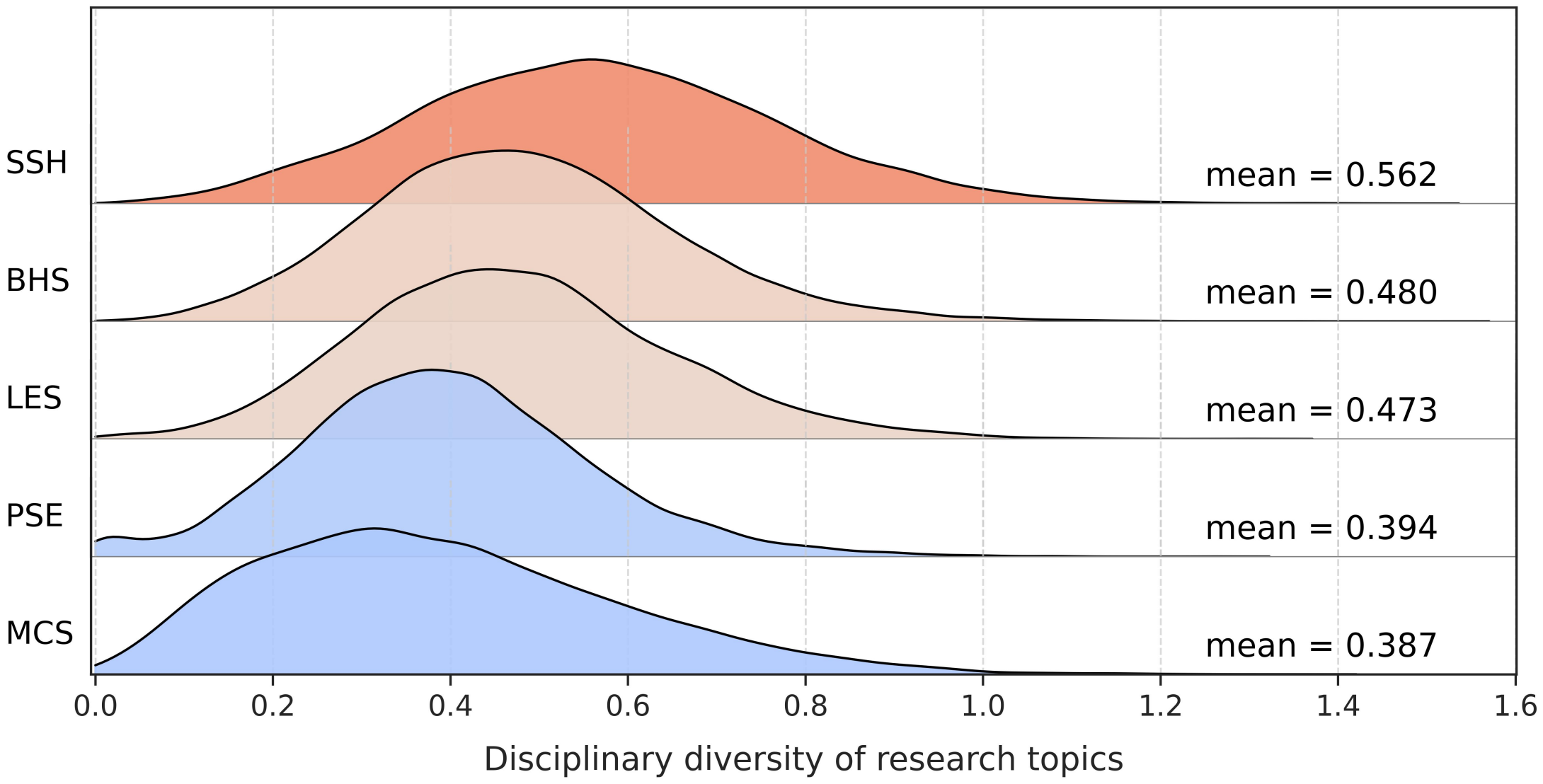

**Figure 9.** Distribution of disciplinary diversity across the five main fields of science.

## 3.3 Patterns of cross-disciplinary knowledge integration

In contrast to disciplinary diversity, cross-disciplinary knowledge integration shows a remarkably different pattern. Figures 10 and 11 reveal that the level of knowledge integration is generally low, with substantial variation across fields. Although low overall, the prominent role of BHS is particularly evident, with a mean knowledge integration score of 0.176, more than double that of SSH (0.065). This pattern is also clearly visible in Figure 10, where red research topics concentrate in the BHS region, contrasting the blue-dominated SSH and MCS regions. The knowledge integration scores for topics are heavily right-skewed (Figure 11), especially in SSH and MCS.

The sharp difference in knowledge integration scores between BHS and SSH may be partly explained by several factors. First, this difference may stem from the differences in their research objects. BHS research often focuses on well-defined entities such as diseases, drugs, cells, or biological mechanisms, described using highly standardized and controlled vocabularies such as MeSH (Lowe & Barnett, 1994). This shared terminology facilitates a common understanding among BHS researchers and provides a solid foundation for the search and utilization of relevant knowledge. In contrast, research objects in SSH are more complex and harder to define. Different researchers may have varying interpretations and expressions of the same object, leading to diverse terminology that hinders effective identification of relevant literature and integration of knowledge.

Second, some research paradigms of BHS studies are more integrative in nature. For instance, translational medicine, which aims to bridge basic research with clinical applications (Woolf, 2008), and systems biology, which attempts to understand complex biological systems holistically (Kitano, 2002), requires integrating knowledge from different disciplines. In contrast, while SSH topics attract diverse interests, different disciplines may tend to conduct research in parallel. This results in topics with high disciplinary diversity but low cross-disciplinary knowledge integration, i.e., multidisciplinary research topics (van den Besselaar & Heimeriks, 2001).

Third, the inclusion criteria of scientific papers in this study may affect the measurement of cross-disciplinary knowledge integration for SSH topics. Compared to STEM fields, the literature in SSH has a longer citation half-life, and books play a more important role (Glänzel & Schoepflin, 1995; Larivière et al., 2006). Our dataset is limited to a relatively short period (2000-2022) and focuses only on articles, reviews, and proceedings papers. This may not fully capture long-term citations and book citations. Therefore, the knowledge integration scores for SSH topics may be underestimated.

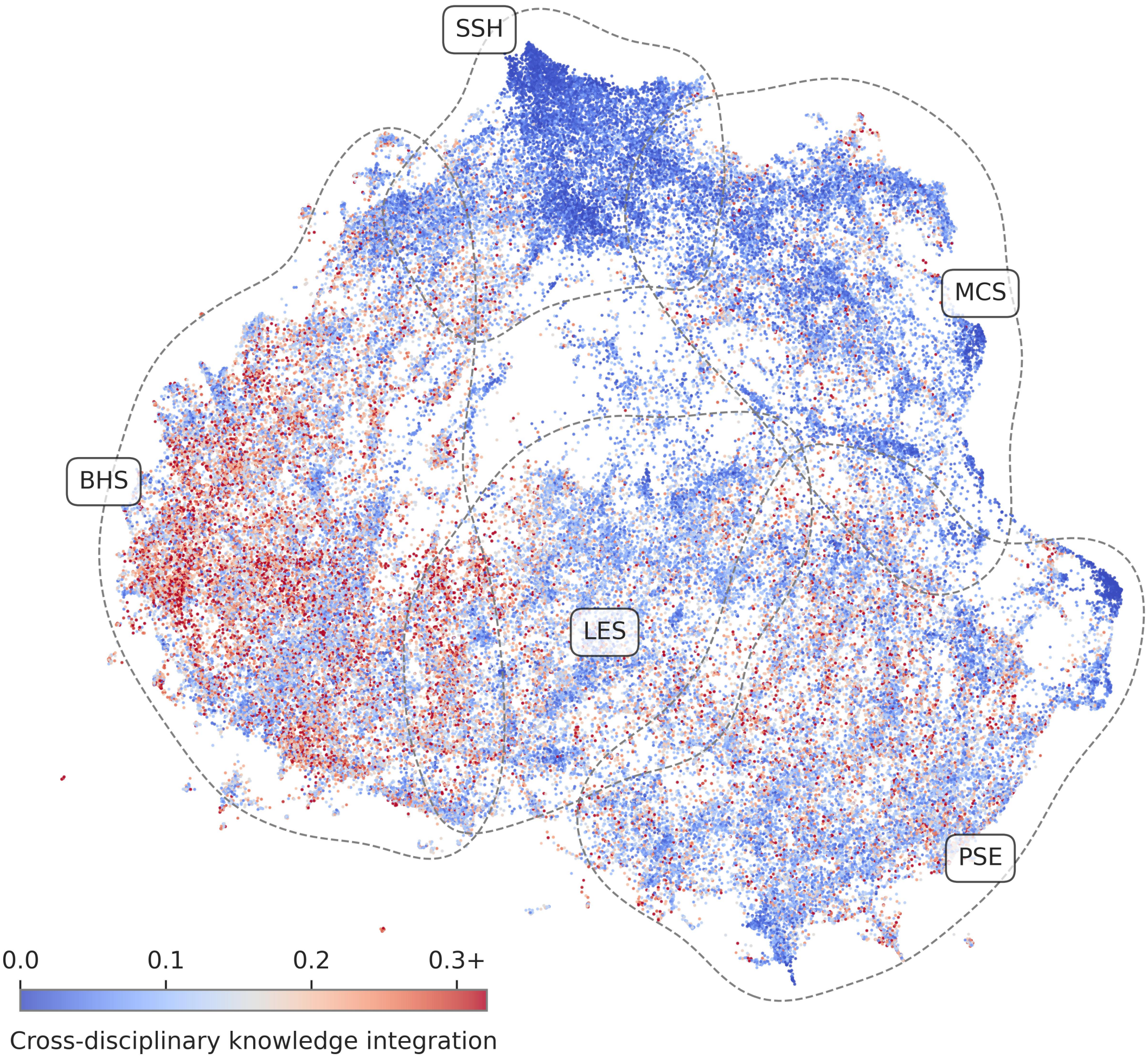

**Figure 10.** Overlay map showing cross-disciplinary knowledge integration (CCS) at the topic level. Each point represents a research topic, colored by its CCS value. High CCS values are concentrated in the BHS and LES regions, while SSH and MCS regions are dominated by lower values despite their high diversity. Dashed lines delineate the main fields of science.

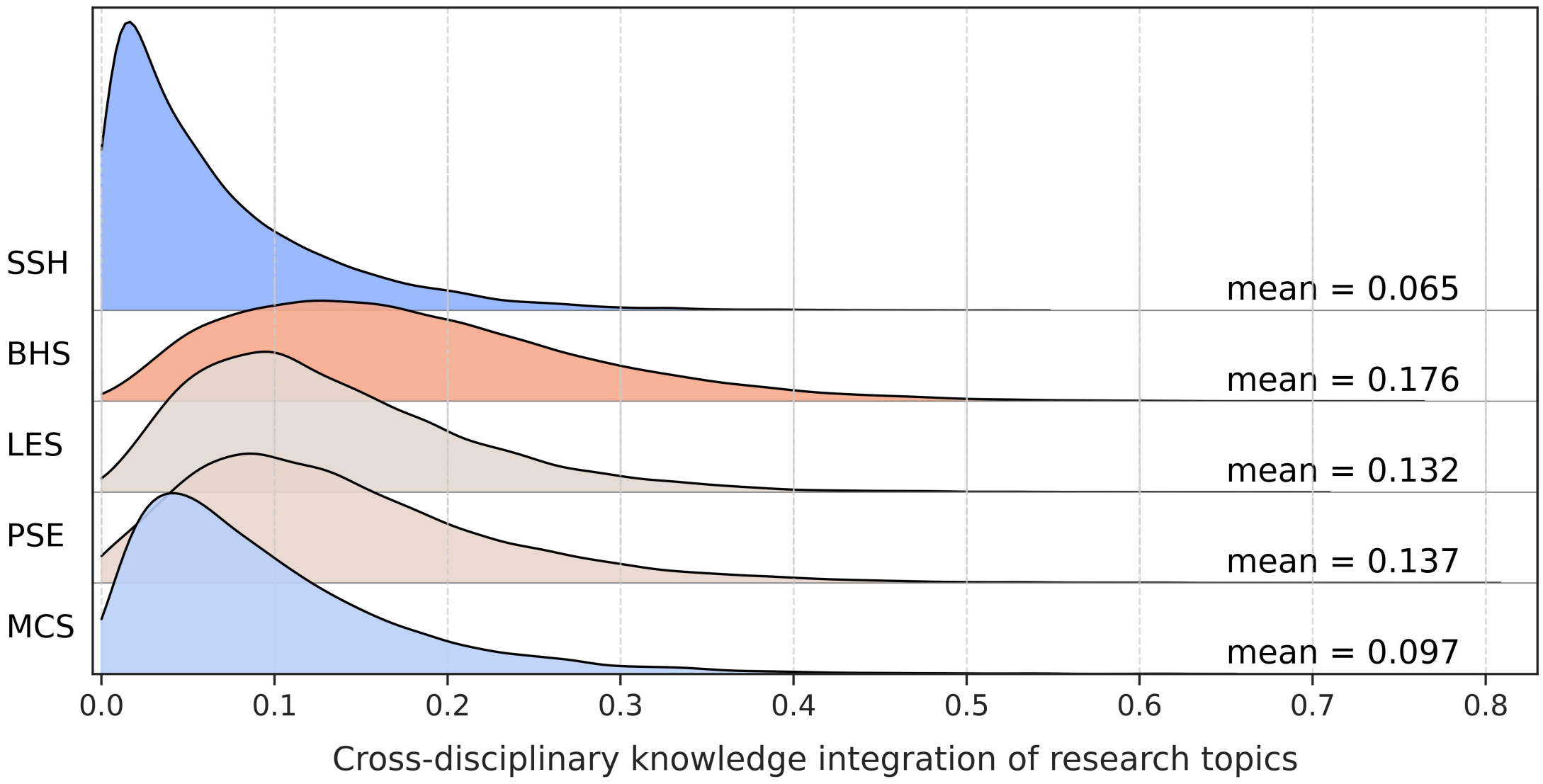

**Figure 11.** Distribution of cross-disciplinary knowledge integration across the five main fields

of science.

To further examine whether CCS captures information distinct from existing indicators, Table 1 reports the Spearman rank correlations among CCS, network density, a cross-disciplinary variant of density (CD Density), Rao-Stirling Diversity (RSD), the diversity indicator constructed in this study (DIV), and topic size. CCS correlates only moderately with density (0.472), indicating that the two indicators capture substantially different information. To isolate the contribution of the denominator design, we constructed CD Density, which shares the same numerator as CCS (cross-disciplinary citation count) but uses a standard density denominator (i.e., the maximum possible number of edges). The correlation between CD Density and CCS is 0.606, confirming that the denominator design substantially changes topic rankings. Moreover, CD Density correlates with topic size at -0.402, while CCS correlates at 0.329, demonstrating that conventional density denominators systematically penalize larger topics and that the CCS denominator corrects this scale dependence. CCS also correlates only weakly with RSD (0.171) and DIV (0.137), whereas RSD and DIV are highly correlated (0.851). This suggests that CCS captures a dimension of interdisciplinarity that is not reflected in diversity indicators, although the low correlations are partly expected because CCS measures within-topic citation behavior rather than disciplinary composition.

**Table 1.** Spearman rank correlations among interdisciplinarity indicators and topic size (N = 101,022 topics).

| | CCS | Density | CD density | Rao-Stirling diversity | DIV | Topic size |
| --- | --- | --- | --- | --- | --- | --- |
| CCS | 1.000 | | | | | |
| Density | 0.472 | 1.000 | | | | |
| CD density | 0.606 | 0.897 | 1.000 | | | |
| Rao-Stirling diversity | 0.171 | 0.035 | 0.260 | 1.000 | | |
| DIV | 0.137 | -0.149 | 0.112 | 0.851 | 1.000 | |
| Topic size | 0.329 | -0.449 | -0.402 | -0.078 | 0.095 | 1.000 |

Note: CD density is a variant of network density sharing the same numerator as CCS and the same denominator as density.

## 3.4 Interdisciplinarity across research topics

Combining disciplinary diversity and knowledge integration yields the overlay map showing the interdisciplinarity at the topic level in Figure 12. Quantitative statistics at the main field level are available in Figure 13. On average, research topics in BHS are the most interdisciplinary (0.276), followed by LES (0.238) and PSE (0.219). Despite having the highest disciplinary diversity, the interdisciplinarity of SSH topics is the lowest. This finding again shows the importance of knowledge integration. Interdisciplinary research depends not only on the breadth of disciplinary perspectives involved, but also on the effective synthesis of their knowledge.

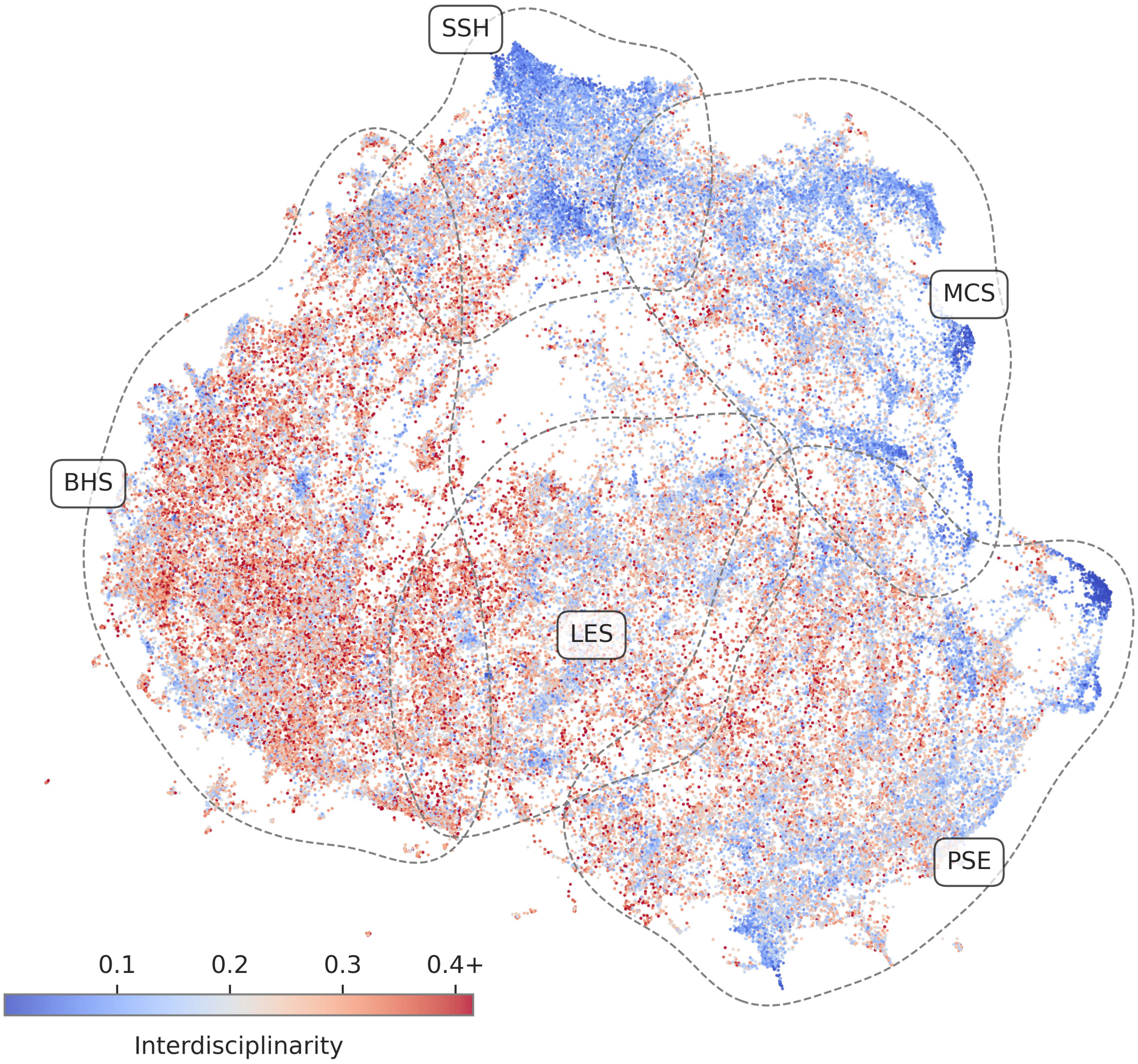

**Figure 12.** Overlay map showing interdisciplinarity at the topic level. Each point represents a research topic, colored by its interdisciplinarity score. BHS topics exhibit the highest overall interdisciplinarity, combining high diversity with high knowledge integration. SSH topics, despite high diversity, score lower due to limited cross-disciplinary citation exchange. Dashed lines delineate the main fields of science.

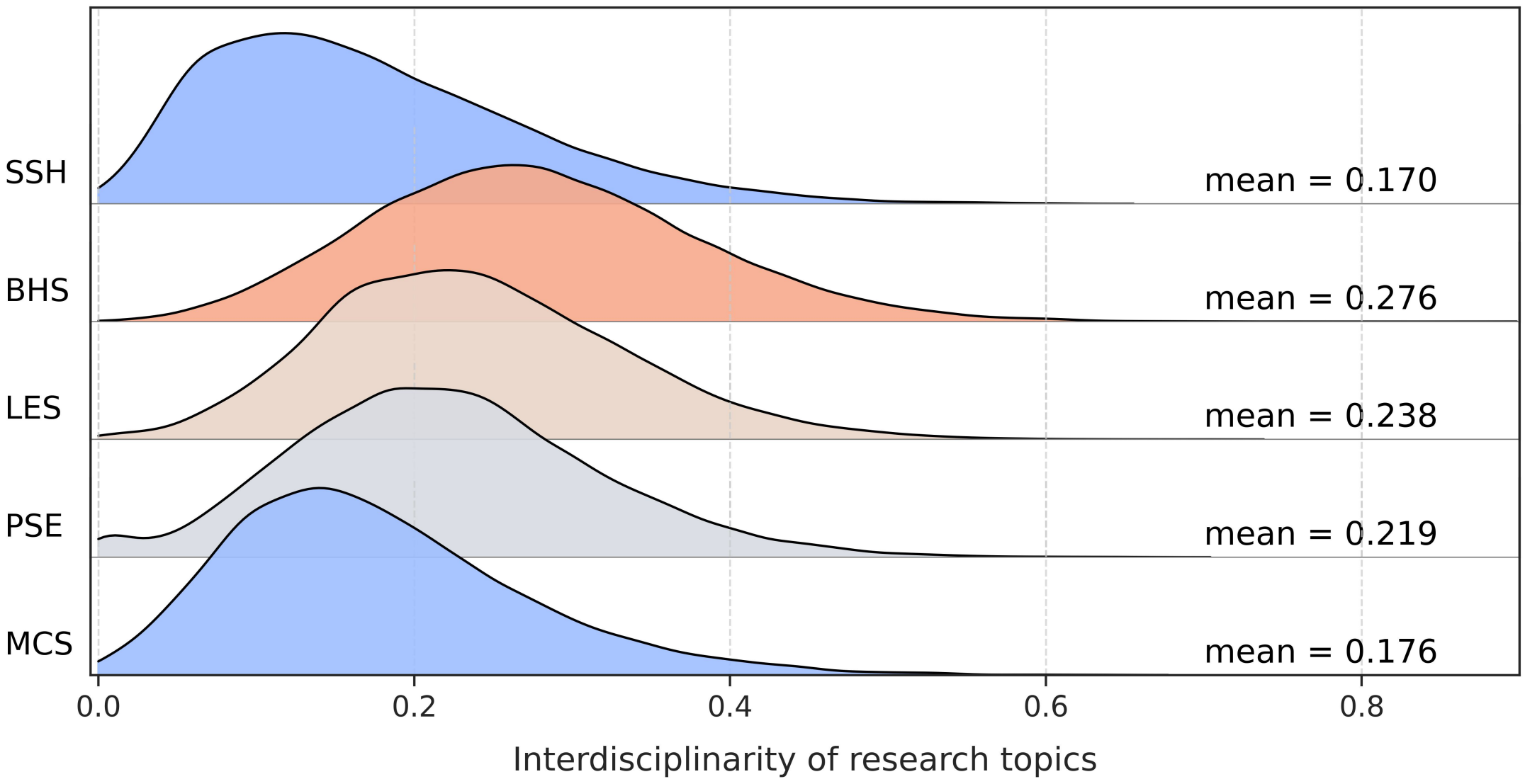

**Figure 13.** Distribution of interdisciplinarity across the five main fields of science.

Table 2 lists the most interdisciplinary research topics, which often address complex, problem-oriented questions that transcend disciplinary boundaries. For example, research on “*Digit ratio (2D:4D) and human traits*” combines knowledge from developmental biology, endocrinology, and psychology to explore the hormonal roots of human behavior. On the application side, sports science researchers have explored its potential as a predictor for athletic success (Disterhaupt et al., 2022). Similarly, research on “*YouTube as a source of health information*” combines knowledge from information and health sciences and other disciplines to tackle the modern challenge of online medical information (Li et al., 2020). These examples illustrate how the need to solve complex real-world problems drives collaboration among researchers and the synthesis of disciplinary knowledge.

**Table 2**. Research topics with the highest interdisciplinarity scores.

| Topic ID | Size | Interdisciplinarity | Description |
| --- | --- | --- | --- |
| 2965 | 899 | 0.90 | Digit ratio (2D:4D) and human traits |
| 1800 | 987 | 0.75 | Functions of Apelin and APJ receptor |
| 6464 | 749 | 0.72 | Trimethylamine N-Oxide and cardiovascular health |
| 17252 | 537 | 0.71 | Abstract to full publication in medical research |
| 34231 | 372 | 0.70 | Kratom: Pharmacological effects and risks |
| 727 | 1,144 | 0.70 | Chytridiomycosis and amphibian extinctions |
| 3789 | 853 | 0.69 | Pentraxin 3 (PTX3) in immunity and inflammation |
| 8369 | 696 | 0.69 | Mycobacterium ulcerans and Buruli Ulcer disease |
| 29921 | 406 | 0.69 | Tissue clearing and 3D imaging techniques |
| 7376 | 721 | 0.68 | YouTube as a source of health information |

However, high diversity does not always coincide with high integration. Table 3 shows research topics that possess the highest in disciplinary diversity but a low CCS. These topics, predominantly from SSH, involve publications from many disciplines but show minimal cross-disciplinary knowledge exchange through citations. For instance, “*Scientific writing and* *publishing guidance*” has the highest diversity score (1.50) but a CCS of only 0.05. Although researchers from virtually every discipline contribute to this topic, they rarely cite across disciplinary lines, as writing conventions are typically discussed within each field’s literature. Similarly, topics such as “*Gender inequality in academia during COVID-19*” and “*Diversity, equity, and inclusion in scientific disciplines*” span multiple disciplines but exhibit minimal cross-disciplinary citation, reflecting parallel contributions from different fields rather than integrated knowledge production.

**Table 3**. Research topics with high disciplinary diversity but low cross-disciplinary citation sufficiency (CCS).

| Topic ID | Size | Diversity | CCS | Description |
| --- | --- | --- | --- | --- |
| 36597 | 355 | 1.50 | 0.05 | Scientific writing and publishing guidance |
| 14681 | 574 | 1.43 | 0.03 | Systematic review and meta-analysis methodology |
| 67598 | 184 | 1.36 | 0.02 | Diversity, equity, and inclusion in scientific disciplines |
| 50846 | 266 | 1.35 | 0.04 | Retrospective medical diagnosis of historical figures |
| 35626 | 362 | 1.20 | 0.05 | Gender inequality in academia during COVID-19 |
| 22043 | 481 | 1.17 | 0.05 | Qualitative research methodology |
| 56188 | 239 | 1.15 | 0.05 | Perceptual, linguistic, and sociocultural dimensions of olfaction |
| 9034 | 679 | 1.15 | 0.05 | Safety, economics, and societal impacts of genetically modified crops |
| 27440 | 428 | 1.14 | 0.05 | Medical knowledge in medieval Islamic and Persian traditions |
| 33022 | 381 | 1.11 | 0.03 | Bibliometrics of Latin American scientific production |

## 3.5 Temporal evolution of interdisciplinarity

To examine temporal dynamics, we calculate disciplinary diversity, knowledge integration, and interdisciplinarity of research topics annually from 2000 to 2022 using a non-cumulative approach. Following the practice in Zhou et al. (2022), we first present the evolution of the distributions of these three metrics at the main field level in Figure 14. A consistent increasing trend is observed in all metrics and fields, with the largest gains in diversity for SSH topics ($\Delta=0.23$) and knowledge integration for BHS topics ($\Delta=0.17$). This confirms that science is becoming more interdisciplinary, though evolutionary patterns vary by field.

The change in the shape of the diversity distribution is particularly noteworthy. In the early 2000s, the distribution of diversity is bimodal, suggesting the coexistence of two types of research topics: a large group of traditional, specialized topics with low disciplinary diversity, and a small group of topics that attract attention from a wider range of disciplines. Over time, the two peaks gradually merge into a single, broader unimodal distribution centered at a higher value of diversity. This structural shift suggests that diverse disciplinary engagement has become more mainstream, blurring the once-clear boundaries between specialized and multidisciplinary research. Rather than a separate or niche activity, involvement of multiple disciplines within research topics has become a more common and mainstream feature across the scientific landscape.

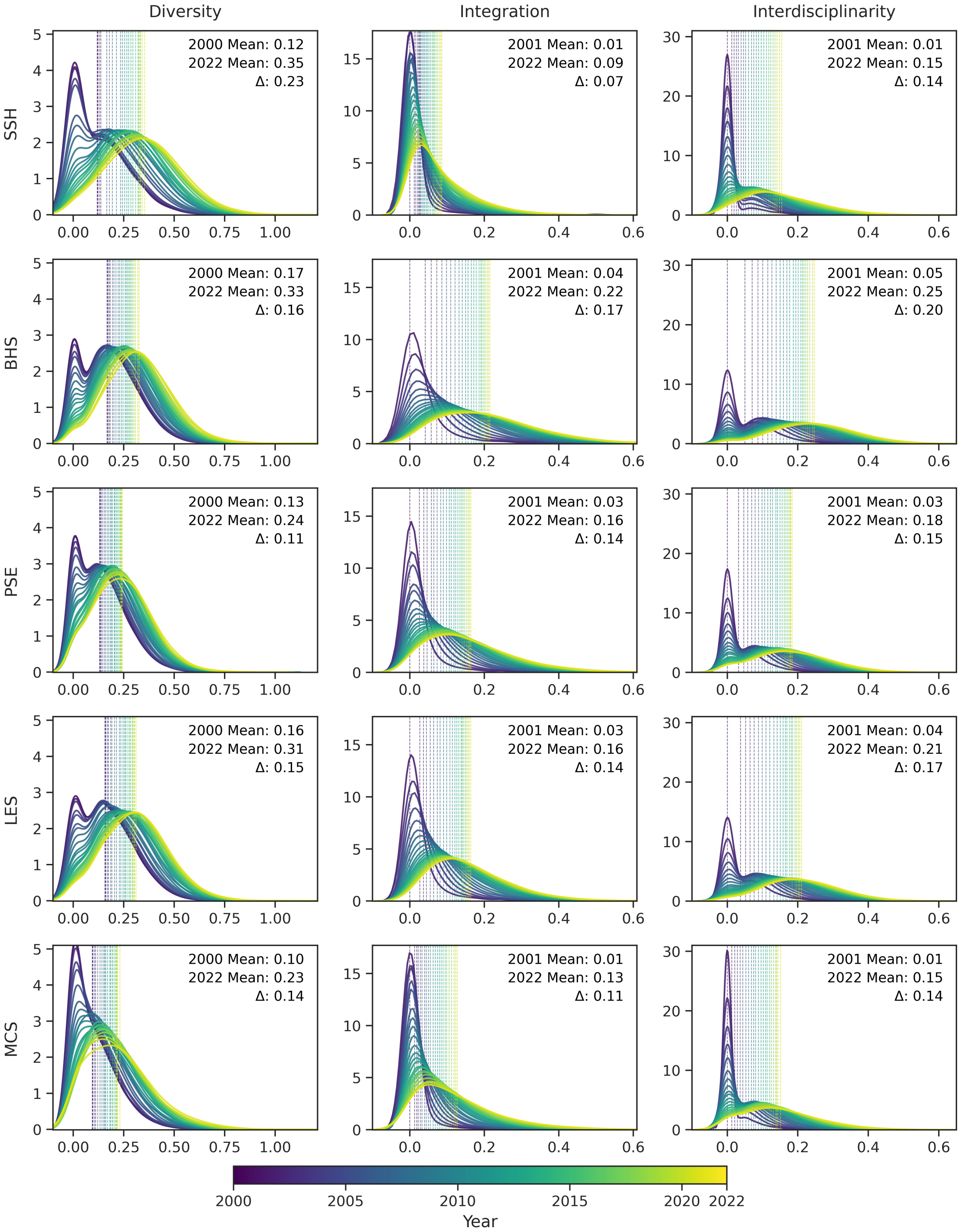

**Figure 14.** Evolution of the diversity, integration, and interdisciplinarity distribution of research topics. Each row corresponds to a main field of science, and each column corresponds to a metric. Solid lines in each subplot represent the kernel density distribution of a specific year, with its color indicating the temporal progression from 2000 (purple) to 2022 (yellow). The vertical dotted lines represent the mean values of a metric in a specific year. The total change ($\Delta$) is also annotated.

The increasing trend in interdisciplinarity is visually illustrated in the overlay maps in Figure 15. The four maps reveal a progressive “warming” of the landscape of science, with the increasing prevalence and intensity of interdisciplinary hotspots from 2005 to 2022. This visual evidence corroborates the quantitative results from the distribution analysis. Furthermore, these maps also show how the scientific community can rapidly respond to new challenges. In subplot (d), a dense interdisciplinary cluster of COVID-19 research becomes prominently visible, which was not the case in previous years. It serves as a compelling example of how a pressing societal challenge can catalyze the use of knowledge from diverse disciplines, including virology, immunology, psychology, computer science, transportation, tourism, and more (Wen et al., 2021).

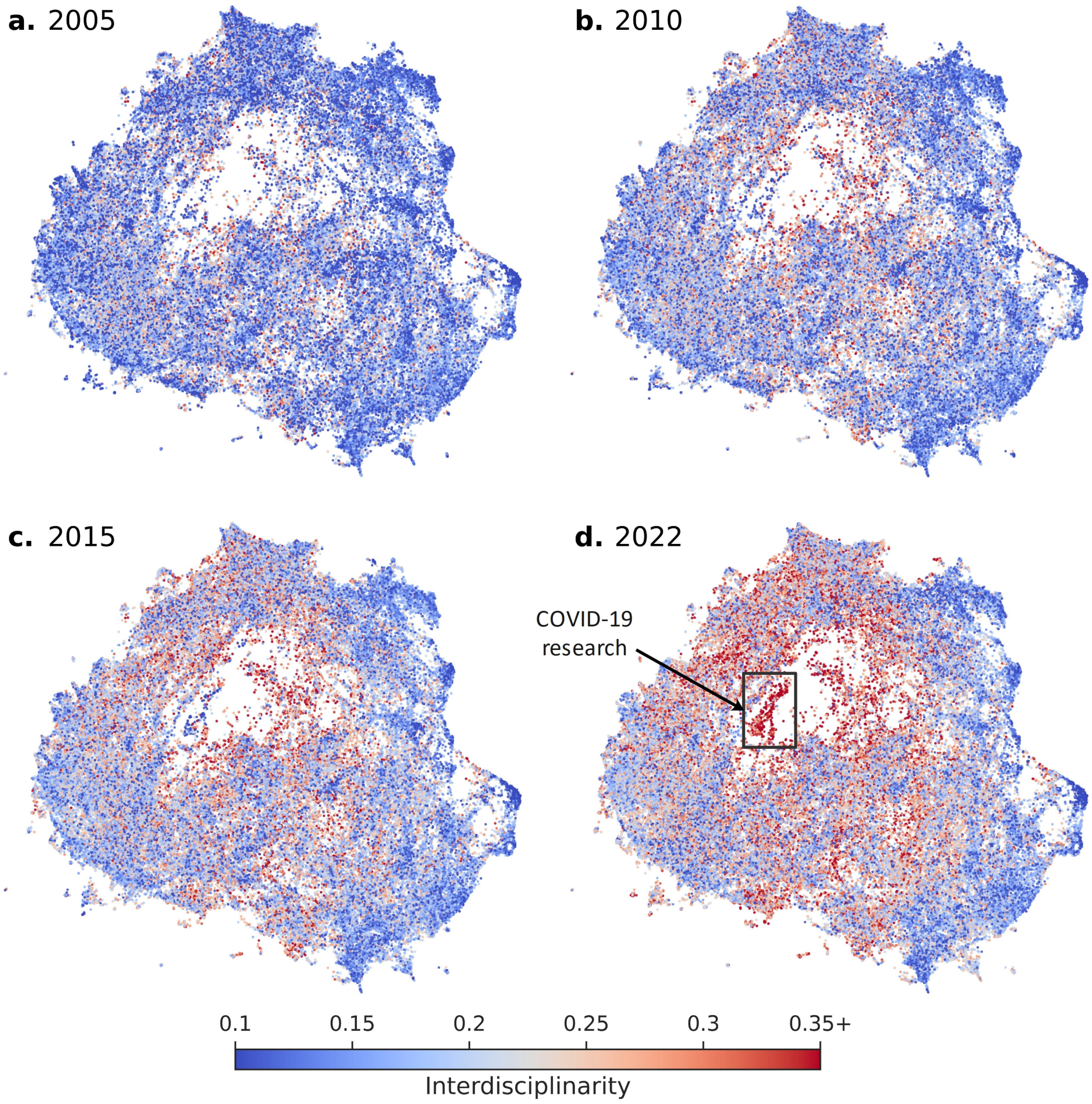

**Figure 15.** Overlay maps showing the evolution of interdisciplinarity at the topic level from 2005 to 2022. The research on COVID-19 is highlighted in subplot (d) as a prominent cluster of newly emerged, highly interdisciplinary topics.

To further understand these dynamics from the perspective of individual topics, we calculate the probability of a research topic changing its interdisciplinary type from one year to the next. We classify topics into four interdisciplinary types based on whether their diversity and integration scores for a given year are above or below the annual average. Specifically, a topic is classified as interdisciplinary if both metrics are above the annual average, multidisciplinary if its diversity is above the annual average but its integration is not, monodisciplinary if only one discipline is presented, and specialized if its diversity is below the annual average. Figure 16 shows the transition probabilities between the topic types.

Several key patterns can be observed in the transition probabilities between the topic types. First, all four topic types show a high degree of stability, with the most probable transition being to remain in the current state. This self-retention probability is over 50% for all types except monodisciplinary topics, with interdisciplinary (67%) and specialized topics (63%) being the most stable. Second, the specialized state is the second common destination for topics of other types, acting as a major evolutionary hub. For monodisciplinary topics, the probability of becoming specialized is comparable to remaining in the current state. Even multidisciplinary and interdisciplinary topics have a non-negligible probability of reverting to a specialized state. This may be caused by the dominant role of one or a few disciplines. Third, becoming an interdisciplinary topic is difficult. The average probability of a topic transitioning to this state is relatively low (11%). Topics often fluctuate between the specialized and multidisciplinary state instead. Finally, the mono-disciplinary state is the least probable destination. Monodisciplinary topics have a high probability (59%) of evolving into more complex types in the following year, often acting as an initial stage in a topic’s life cycle. These patterns suggest that, within the fixed-topic framework adopted in this study, research topics show path dependence in their interdisciplinarity profiles. Once a topic broadens its disciplinary base, it is more likely to remain broader than to revert.

To assess whether these transition patterns are driven by topic size or topic age, we group the transition pairs by annual topic size (above or below the median number of publications in year $t$) and topic age (above or below the median number of years since the topic’s first appearance), yielding four subgroups (Appendix E). Path dependence is observed across all subgroups. The diagonal entries remain the largest in every row regardless of size and age. However, self-retention probabilities differ substantially by topic size. For interdisciplinary topics, the self-retention rate reaches 76% for large and young topics and 74% for large and mature topics, but drops to 46% and 42% for their small counterparts. A similar size effect is observed for other topic types. The effect of topic age is comparatively weaker and less consistent. These results indicate that the path dependence finding is not an artifact of topic size or age, but that it is substantially more pronounced for larger topics, whose interdisciplinary profiles are stabilized by a larger and more diverse publication base. For smaller topics, annual fluctuations in the disciplinary composition of a limited number of publications can more readily shift the topic across type boundaries.

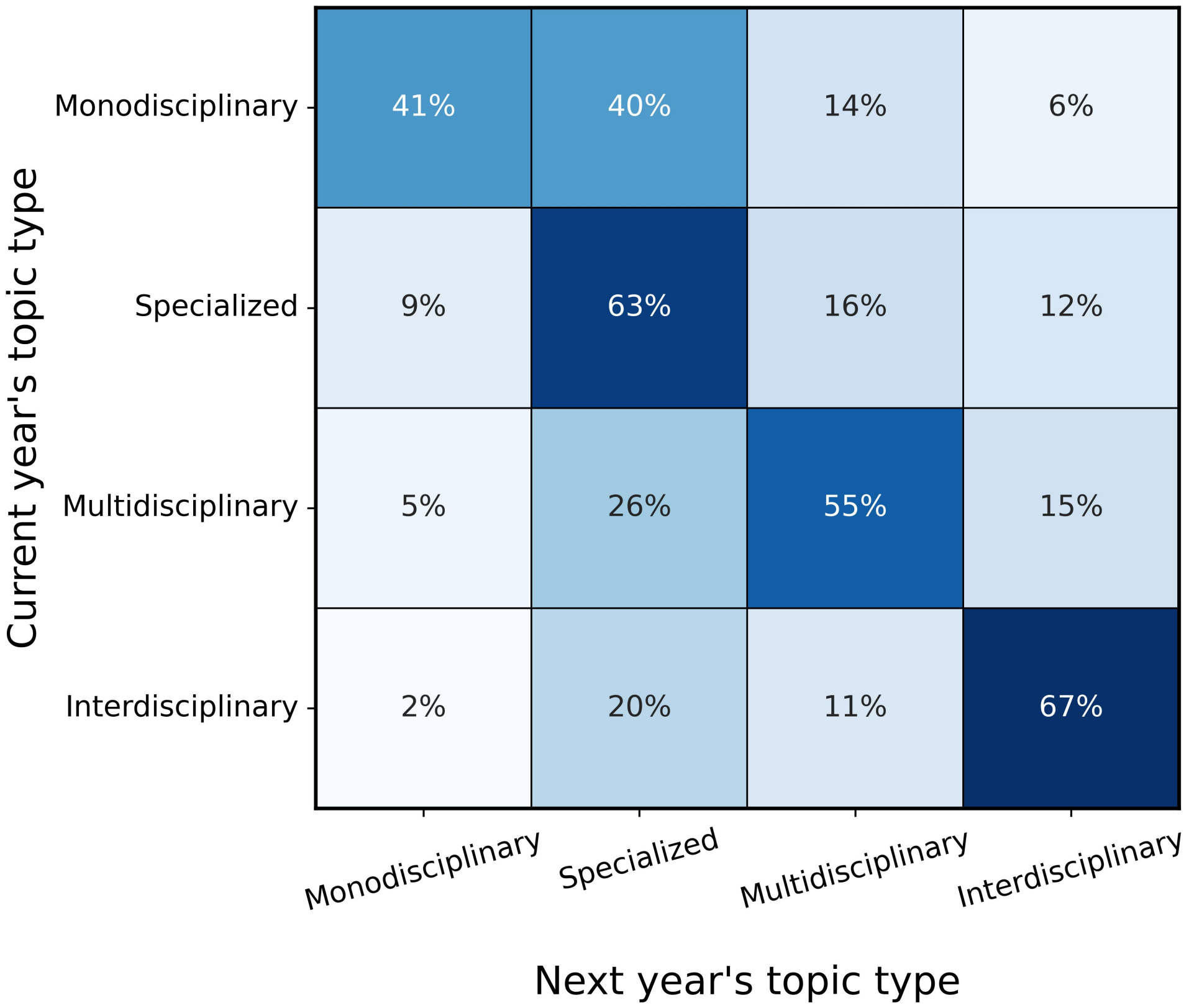

**Figure 16.** Transition matrix showing the probabilities of transitions between topic types for consecutive years.

# 4 Discussion

Interdisciplinary research is widely recognized as essential for addressing complex societal challenges and driving scientific innovation. However, our understanding of how disciplinary knowledge converges across the global scientific landscape is still limited. By moving beyond individual publications to the granularity of research topics, we have provided detailed maps of the distribution of interdisciplinary topics and their evolution over two decades. The results have important implications for research policy and evaluation, as well as for understanding the production of modern scientific knowledge.

First, our results highlight the critical distinction between disciplinary diversity and knowledge integration. High diversity does not necessarily lead to high interdisciplinarity. This is most evident in the contrasting profiles of SSH and BHS. Topics in SSH have the highest disciplinary diversity but the lowest level of cross-disciplinary knowledge integration, whereas topics in BHS score high on both dimensions. This has direct implications for research evaluation, as assessments based solely on diversity indicators may overestimate the interdisciplinary character of research areas where multiple disciplines coexist without substantive knowledge exchange. To ground this argument empirically, we examine associations between diversity and CCS and three topic-level scientometric indicators: citation impact, novelty (Uzzi et al., 2013), and the proportion of publications with funding support. Appendix F reports the results from OLS regressions controlling for topic size, age, and main field fixed effects. Diversity and CCS show opposite-sign associations with citation impact.

Higher diversity is associated with lower citation impact ($\beta = -0.012$, $p < .001$), whereas higher CCS is associated with higher impact ($\beta = 0.024$, $p < .001$). The same divergent pattern holds for funding. For novelty, both dimensions are positively associated, though diversity shows a stronger effect. These results confirm that the two dimensions carry distinct, and in some cases opposing, empirical signals, reinforcing our central argument that diversity alone is an insufficient proxy for interdisciplinarity.

Several factors may contribute to the contrast between SSH and BHS, though they were not directly tested in this study. Prior literature suggests that BHS benefits from shared terminological infrastructures such as MeSH (Lowe & Barnett, 1994), standardized protocols, and integrative research paradigms like translational medicine (Woolf, 2008), all of which facilitate knowledge exchange across disciplinary boundaries. SSH, by contrast, is characterized by greater terminological diversity and a tradition of parallel disciplinary engagement (van den Besselaar & Heimeriks, 2001). The incomplete coverage of SSH literature in citation databases may also contribute to the observed pattern (Aksnes & Sivertsen, 2019). These explanations remain hypotheses that warrant further investigation. Testing the coverage explanation directly would require recomputing CCS using a corpus that includes SSH books and non-English publications, and comparing the resulting BHS–SSH gap with the present estimate. From a policy perspective, our findings suggest that fostering effective knowledge integration may require investment in shared infrastructures (Wirth et al., 2021; Friedman & Worden, 2016) and platforms that bridge methodological differences (Vladova et al., 2025), beyond simply assembling diverse teams. Whether approaches effective in BHS could be adapted to SSH contexts is an open question that merits empirical investigation.

Second, our results reveal the unique role of SSH in the interdisciplinary landscape. Rather than functioning as an integration hub where knowledge systems converge, SSH often serves as the source of research questions that attract attention from across the scientific community. Topics such as online misinformation are framed within SSH but draw parallel contributions from computational science and health science (Ciampaglia, 2018; Bodaghi et al., 2023). This pattern, observed in our data through the combination of high disciplinary diversity and low CCS, suggests that the interdisciplinary contribution of SSH may not be best captured by integration-oriented metrics alone. Evaluation frameworks for SSH research could benefit from recognizing the capacity to frame problems and mobilize diverse scholarly communities as an important form of interdisciplinary engagement, though developing such metrics remains a task for future research.

Third, our analysis of evolution patterns has revealed that IDR has become increasingly prevalent in all fields of science. This finding is consistent with previous studies that have reported a growing trend of IDR within specific domains and fields (Porter & Rafols, 2009; Zhou et al., 2022). By investigating over 33 million publications at the topic level, this study provides a more comprehensive confirmation of this trend across the entire scientific landscape. As the disciplinary boundaries become less rigid, researchers must be equipped with a different set of capabilities. While specialized expertise remains essential, researchers nowadays must also possess a broad scientific perspective and strong collaborative skills, enabling them to find common ground and integrate knowledge with experts from other disciplines. To adapt to this trend, scientific training may benefit from greater emphasis on interdisciplinary competencies alongside specialized expertise (Lyall & Meagher, 2012).

Finally, we have provided not only empirical findings but also a practical approach and maps of science that can be used to navigate and monitor the interdisciplinary landscape. These resources allow for the identification of convergent frontiers and interdisciplinary research hotspots, such as the rapid emergence of a dense and highly interdisciplinary cluster of COVID-19 research. For individual researchers, this map can help situate their research within the global scientific landscape, identify collaborators in related topics, and articulate the broader context and significance of their research. For policymakers, our work supports evidence-based allocation of resources to emerging, problem-oriented research. Institutions may also use these maps to assess their research portfolios and plan strategic investments in novel interdisciplinary research areas.

## 4.1 Limitations and future work

First, our dataset is limited to English-language articles, reviews, and proceedings papers indexed in the Web of Science. This may lead to an underestimation of interdisciplinarity in SSH, where books, book chapters, and non-English publications remain significant channels of scholarly communication. Aksnes and Sivertsen (2019) showed that WoS covers only 23-48% of SSH publications in Norway, compared to 84-89% in the natural sciences and medicine, with books and national-language journals accounting for much of the gap. Similarly, Kulczycki et al. (2018) demonstrated that publication patterns in SSH vary substantially across countries, with non-English and non-journal outputs playing an important role. The lower CCS values observed for SSH topics may therefore partly reflect the incomplete coverage of SSH literature in our dataset, rather than a genuine absence of knowledge integration. Future studies incorporating multilingual and multi-format scholarly outputs would help clarify the extent of this bias. The same coverage restriction may also affect topic granularity calibration. The 80% reference-linkage criterion can exclude reviews drawing heavily on pre-2000 or non-English literature, particularly in SSH, while meta-analyses are especially prevalent in BHS. The resulting benchmark may therefore favor BHS, making the selected global resolution potentially better calibrated for BHS than for SSH or MCS topics.

Second, the framework relies on WoS subject categories to define disciplines. Although our results at the main field level, such as the contrast between BHS and SSH, likely reflect fundamental epistemological differences that would persist under any reasonable classification system, the specific values of diversity and CCS at the subject category level may vary under alternative taxonomies such as Scopus ASJC codes or OpenAlex concepts (Wang & Waltman, 2016). Assessing the sensitivity of the findings to different disciplinary schemas is an important direction for future work.

Third, our topic identification relies on a non-overlapping clustering approach that assigns each paper to a single topic, whereas in practice some publications sit at the boundary between two or more topically related clusters. The papers most affected by this constraint are those with high semantic similarity to multiple topic centroids, which tend to appear in emerging, merging, or splitting research areas where topic boundaries are inherently fluid. For well-established topics with large and cohesive cores, boundary papers constitute a small fraction, and their reassignment is unlikely to substantially alter the metrics.

The potential impact on disciplinary diversity and CCS operates through different mechanisms. For diversity, reassigning a boundary paper changes the disciplinary composition of both the source and the receiving topic. Because boundary papers typically bridge semantically related topics that often share similar disciplinary profiles, the net effect on diversity scores is expected to be small for most topics. For CCS, the direction of impact is less straightforward. Under hard clustering, cross-disciplinary citations between a boundary paper and other papers in its assigned topic count as within-topic citations; under a fractional or dual assignment, some of these citations would be redistributed across topics. However, CCS normalizes by each publication’s estimated citation capacity rather than by network size, which limits the sensitivity to marginal changes in topic membership. Importantly, the paper’s main conclusions concern aggregate patterns across more than 100,000 topics and at the main field level. These large-scale patterns are unlikely to reverse by reassigning boundary papers within individual topics. Nevertheless, topic-level CCS values should be interpreted with the caveat that non-overlapping assignment may introduce noise for topics with porous boundaries. Developing a theoretically consistent extension of CCS under overlapping topic structures remains an open methodological challenge.

Fourth, CCS treats all cross-disciplinary citations equally and cannot distinguish between substantive knowledge integration and perfunctory or auxiliary citation. The citation motivation literature identifies a spectrum of citing behaviors with different implications for knowledge integration (Lyu et al., 2021; Tahamtan & Bornmann, 2019). Some cross-disciplinary citation functions, such as adopting a theoretical framework from another discipline, applying its analytical methods, or comparing its empirical findings, represent substantive knowledge use, and CCS appropriately counts them as evidence of knowledge flow. Others, however, are less indicative of integration, such as background citations that situate a study without drawing on the cited work’s content, authority citations that invoke prominent references for rhetorical purposes, and perfunctory citations driven by convention rather than intellectual engagement. These non-substantive citations inflate the CCS numerator and bias the metric upward.

The magnitude of this bias depends on the prevalence of non-substantive citations among cross-disciplinary references specifically, not among references in general. Perfunctory and authority-driven citations are likely more common within disciplines, where researchers are more familiar with canonical references and face stronger social expectations to cite them, than across disciplinary boundaries, where citing an unfamiliar work typically requires a more deliberate decision. If this is the case, the proportion of non-substantive citations in cross-disciplinary references would be lower than in within-discipline references, and CCS would be less affected by citation motive heterogeneity than raw citation counts. However, the opposite pattern is also conceivable in fields where cross-disciplinary citing norms are less established and symbolic citations serve to signal breadth. Resolving this empirical question would require citation context analysis with full-text data, which is unavailable at the present scale.

At the main field level, differences in citation practices could introduce further asymmetry. If SSH topics, where citation traditions emphasize broader contextualization, contain a higher proportion of non-substantive cross-disciplinary references than BHS topics, where citations more often reflect methodological or empirical use, then CCS would be relatively more inflated in the former. This would mean the observed gap in knowledge integration between these fields is relatively conservative. The true gap may be larger than what CCS captures. As discussed in Section 2.5.2, the $\alpha$ parameter partially mitigates this concern by discounting each publication’s reference count to approximate the proportion of topically relevant references. This adjustment operates in the denominator of CCS and reduces the risk that perfunctory references inflate the baseline expectation. However, it does not filter individual citations in the numerator, and therefore cannot substitute for a direct classification of citation functions. Integrating CCS with citation context analysis at a subsample level, where full-text data are available, is an important direction for future research. Moreover, the interpretation of cross-disciplinary citation links as knowledge exchange also raises the issue of author self-citation, which we did not exclude from the CCS numerator. Although such links may reflect genuine integration, variation in self-citation practices across topics and fields could affect CCS comparisons.

Fifth, our longitudinal analysis adopts a fixed-topic framework in which topics are identified once from the full 2000-2022 publication set, and annual diversity and CCS values are then calculated for each topic-year combination. This design enables consistent tracking of the same topic over time, but it also means that topic boundaries in earlier years are partly defined by publications that appeared in later years. For topics that grew substantially, split, or merged during the study period, early-year metrics may reflect a topic composition that had not yet fully materialized at that time. The path dependence observed in topic-type transitions should therefore be interpreted as a property of topics as retrospectively defined, rather than as a real-time evolutionary dynamic. An alternative approach that re-identifies topics within successive time windows would avoid this retrospective bias but sacrifice cross-period comparability, as topics could not be tracked as stable units. The trade-off between temporal consistency and retrospective bias is inherent to large-scale science mapping and is not unique to the present study.

# 5 Conclusions

In this paper, we have mapped the evolving interdisciplinary landscape of science by analyzing over 33 million Web of Science publications from 2000 to 2022. We have moved beyond publication-level and journal-level analyses by adopting research topics as the unit of analysis, as they provide a fine-grained and problem-oriented perspective on interdisciplinary research. To this end, we have introduced an embedding-based approach for publication-level discipline classification and fine-grained research topic identification. While existing studies have predominantly focused on the disciplinary diversity aspect, we have proposed a novel metric called cross-disciplinary citation sufficiency as a proxy for the level of cross-disciplinary knowledge integration within research topics. We have then combined this cross-disciplinary knowledge integration metric with traditional disciplinary diversity metrics to construct a comprehensive measure of topic interdisciplinarity.

Our empirical results reveal a heterogeneous interdisciplinary landscape of science, from which a distinction between disciplinary diversity and knowledge integration is observed. We found that these two aspects of interdisciplinarity do not always align. Research topics in the social sciences and humanities exhibit the highest disciplinary diversity but the lowest cross-disciplinary knowledge integration score. Conversely, topics in the biomedical and health sciences are the most interdisciplinary overall, as they score high on both aspects. The longitudinal analysis further provides evidence that science in general is becoming increasingly interdisciplinary, although the evolution pattern varies across fields. While attaining a high level of interdisciplinarity remains challenging, within our retrospective fixed-topic framework, topics that have broadened their disciplinary base tend to maintain their interdisciplinarity profile, particularly larger topics whose diverse publication base stabilizes their interdisciplinary character.

These findings carry important implications for science policy and research evaluation. The gap between diversity and integration suggests that encouraging diverse participation alone may not be sufficient for achieving interdisciplinarity. Policies aiming at fostering interdisciplinary research could benefit from complementary investment in mechanisms that facilitate knowledge exchange, such as shared infrastructures and common terminological frameworks, though the effectiveness of such interventions remains to be empirically tested. Moreover, the distinct profile of SSH, where disciplines gather around shared questions without necessarily integrating their knowledge, suggests that evaluation frameworks may need to accommodate different modes of interdisciplinary engagement across fields. The science maps and metrics provided in this study may offer practical tools for monitoring these dynamics and supporting evidence-based decision-making.

## Data availability

The data used in this study are proprietary and were accessed under a license agreement with Elsevier and Clarivate. The authors are not allowed to share the data. The science maps derived from this study are publicly available at https://doi.org/10.5281/zenodo.18227598.

## Declaration of generative AI and AI-assisted technologies in the manuscript preparation process

During preparation of this manuscript, the authors used Claude Opus 4.6 solely to improve the language and readability of text written by the authors. The authors carefully reviewed and edited the suggested changes and take full responsibility for the final content of the article.

## Ethics statement

This study analyzed bibliographic records at the publication and topic levels. The manual assessments were carried out by members of the author team, and no external participants were recruited. Ethics committee approval and informed consent were therefore not applicable.

## CRediT authorship contribution statement

**Zhentao Liang:** Conceptualization, Methodology, Data curation, Formal analysis, Investigation, Writing – original draft. **Nees Jan van Eck:** Writing – review & editing, Methodology, Data curation, Investigation. **Jin Mao:** Conceptualization, Methodology, Writing – review & editing. **Gang Li:** Conceptualization, Investigation, Writing – review & editing.

## Declaration of Competing Interest

The authors declare no competing interests.

## Acknowledgements

This study was funded by the National Natural Science Foundation of China (Grant Nos. 72504210, 72174154, 71921002), the China Postdoctoral Science Foundation (Grant Nos. 2025M773208, 2026T190852), and the open research fund of the Data and Knowledge Science

Laboratory, National Science Library (Chengdu), Chinese Academy of Sciences (Grant No. CLASLKJ202502). Zhentao Liang would also like to give special thanks to his wife Lishan Mai and his family for their unwavering support. To anyone who actually read this far: Thank you 谢谢你们.

## Appendix A

**Table A1.** Sensitivity of CCS to the adjustment parameter $\alpha$.

| $\alpha$ | Spearman’s $\rho$ vs $\alpha=0.5$ | Median rank shift | Main field ranking (averaged CCS) |
| --- | --- | --- | --- |
| 0.1 | 0.995 | 891 (0.88%) | BHS > PSE > LES > MCS > SSH |
| 0.2 | 0.998 | 699 (0.69%) | BHS > PSE > LES > MCS > SSH |
| 0.3 | 1.000 | 483 (0.48%) | BHS > PSE > LES > MCS > SSH |
| 0.4 | 1.000 | 251 (0.25%) | BHS > PSE > LES > MCS > SSH |
| **0.5** | **1.000** | **0 (0%)** | **BHS > PSE > LES > MCS > SSH** |
| 0.6 | 1.000 | 266 (0.26%) | BHS > PSE > LES > MCS > SSH |
| 0.7 | 1.000 | 540 (0.53%) | BHS > PSE > LES > MCS > SSH |
| 0.8 | 0.999 | 828 (0.82%) | BHS > PSE > LES > MCS > SSH |
| 0.9 | 0.997 | 1126 (1.11%) | BHS > PSE > LES > MCS > SSH |
| 1.0 | 0.995 | 1431(1.42%) | BHS > PSE > LES > MCS > SSH |

Note: Spearman’s $\rho$ indicates the rank correlation of topic-level CCS values against the baseline ($\alpha = 0.5$). Median rank shift refers to the median of absolute differences in topic rankings between each $\alpha$ setting and the baseline, expressed in number of positions and as a percentage of the total number of topics ($N = 101,022$). Field ranking lists the five main fields in descending order of mean CCS.

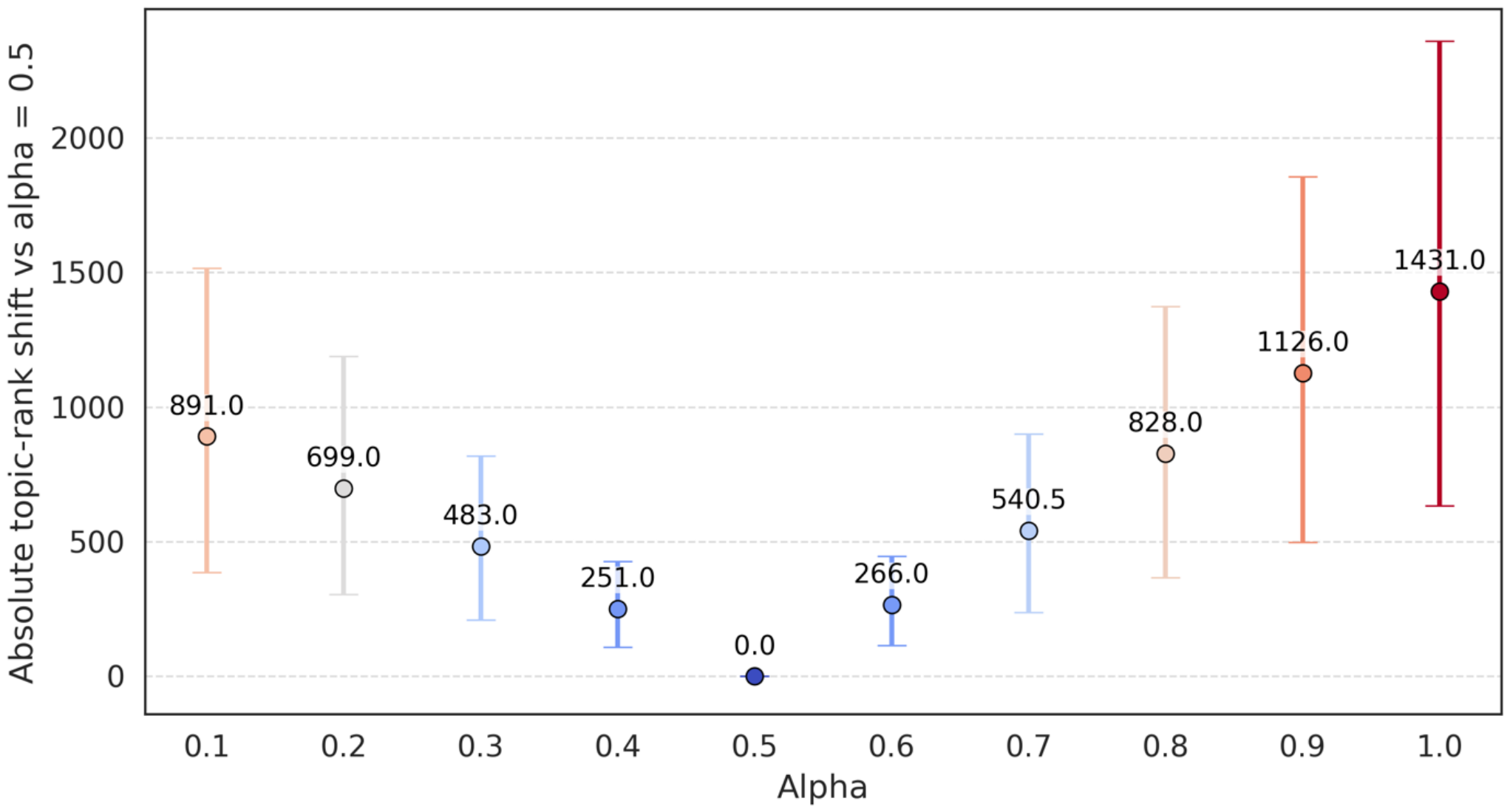

**Figure A1.** Distribution of median rank shift in topic-level CCS rankings relative to the baseline ($\alpha = 0.5$), with error bars indicating the interquartile range.

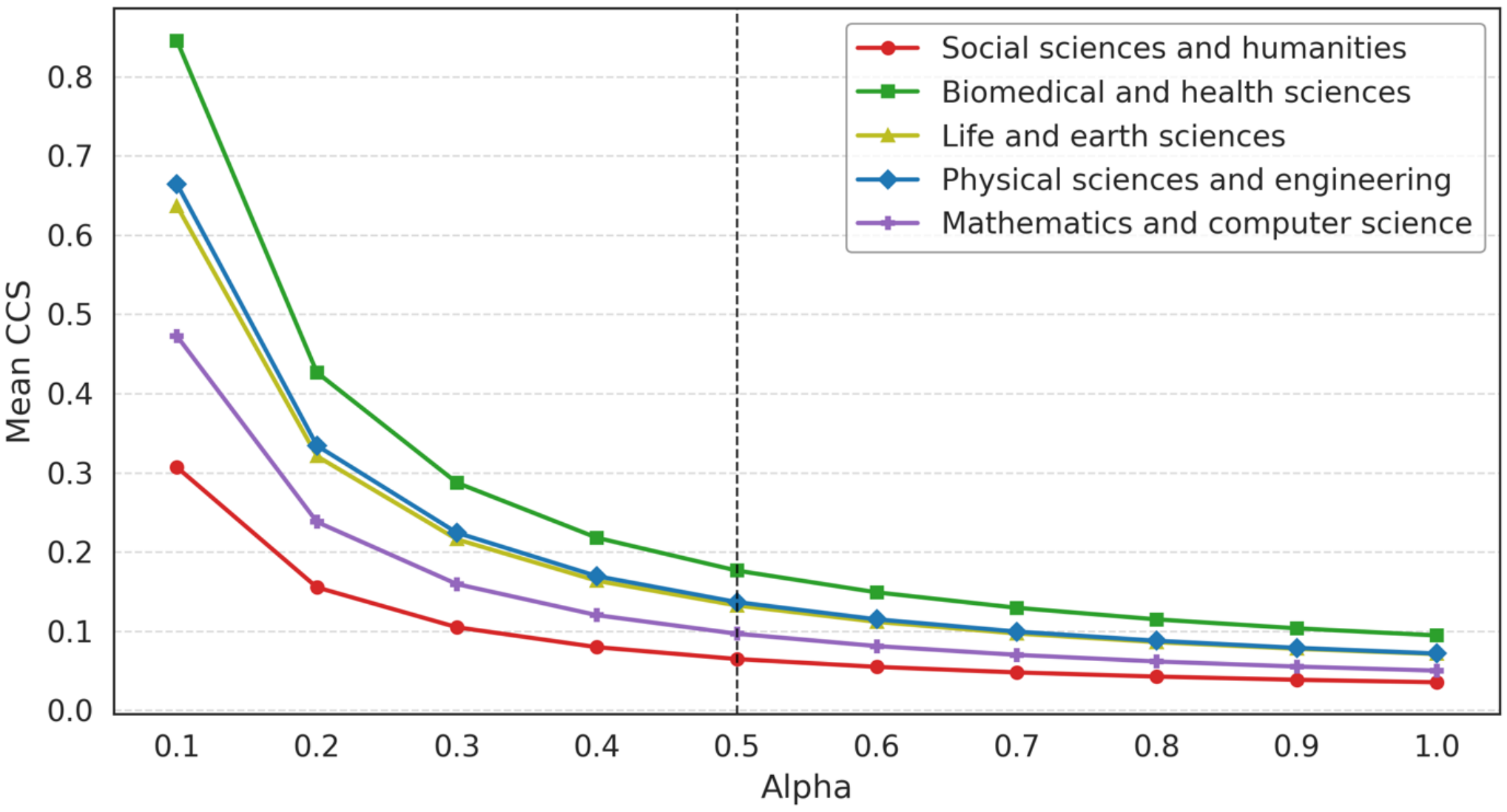

**Figure A2.** Mean CCS across main fields as a function of $\alpha$ (0.1 to 1.0). The dashed line marks the baseline setting ($\alpha = 0.5$).

# Appendix B

**Table B1.** Manual evaluation results of the publication-level discipline classification.

| Validation sample | Method | N | Reasonable rate (E1) | Reasonable rate (E2) | Agreement | Cohen’s $\kappa$ |
| --- | --- | --- | --- | --- | --- | --- |
| Multidisciplinary journals | Embedding | 200 | 97.50% | 97.00% | 99.50% | 0.907 |
| Multidisciplinary journals | Reference-based voting | 200 | 98.00% | 98.50% | 98.50% | 0.564 |
| Multi-SC journals | Embedding | 200 | 99.50% | 99.50% | 100.00% | 1.000 |
| Multi-SC journals | Reference-based voting | 200 | 96.00% | 96.00% | 97.00% | 0.609 |
| All publications | Embedding | 400 | 98.50% | 98.25% | 99.75% | 0.922 |
| All publications | Reference-based voting | 400 | 97.00% | 97.25% | 97.75% | 0.597 |

Note: (E1) and (E2) denote Evaluators 1 and 2, respectively. Agreement is the percentage of publications for which the two evaluators provided the same judgment. It does not denote classification accuracy.

**Table B2.** Field-stratified evaluation results of the publication-level discipline classification.

| Main field | N | Reasonable rate (E) | Reasonable rate (R) | Agreement (E) | Agreement (R) |
| --- | --- | --- | --- | --- | --- |
| BHS | 200 | 97.50% | 96.70% | 100.00% | 98.11% |
| LES | 48 | 97.92% | 97.96% | 100.00% | 95.92% |
| PSE | 135 | 99.63% | 97.35% | 99.26% | 97.73% |
| MCS | 4 | 100.00% | 100.00% | 100.00% | 100.00% |
| SSH | 13 | 100.00% | 100.00% | 100.00% | 100.00% |

Note: (E) denotes the embedding-based method, and (R) denotes the reference-based voting method. The SSH (n = 13) and MCS (n = 4) subsamples are small, so their field-specific results should be interpreted cautiously.

# Appendix C

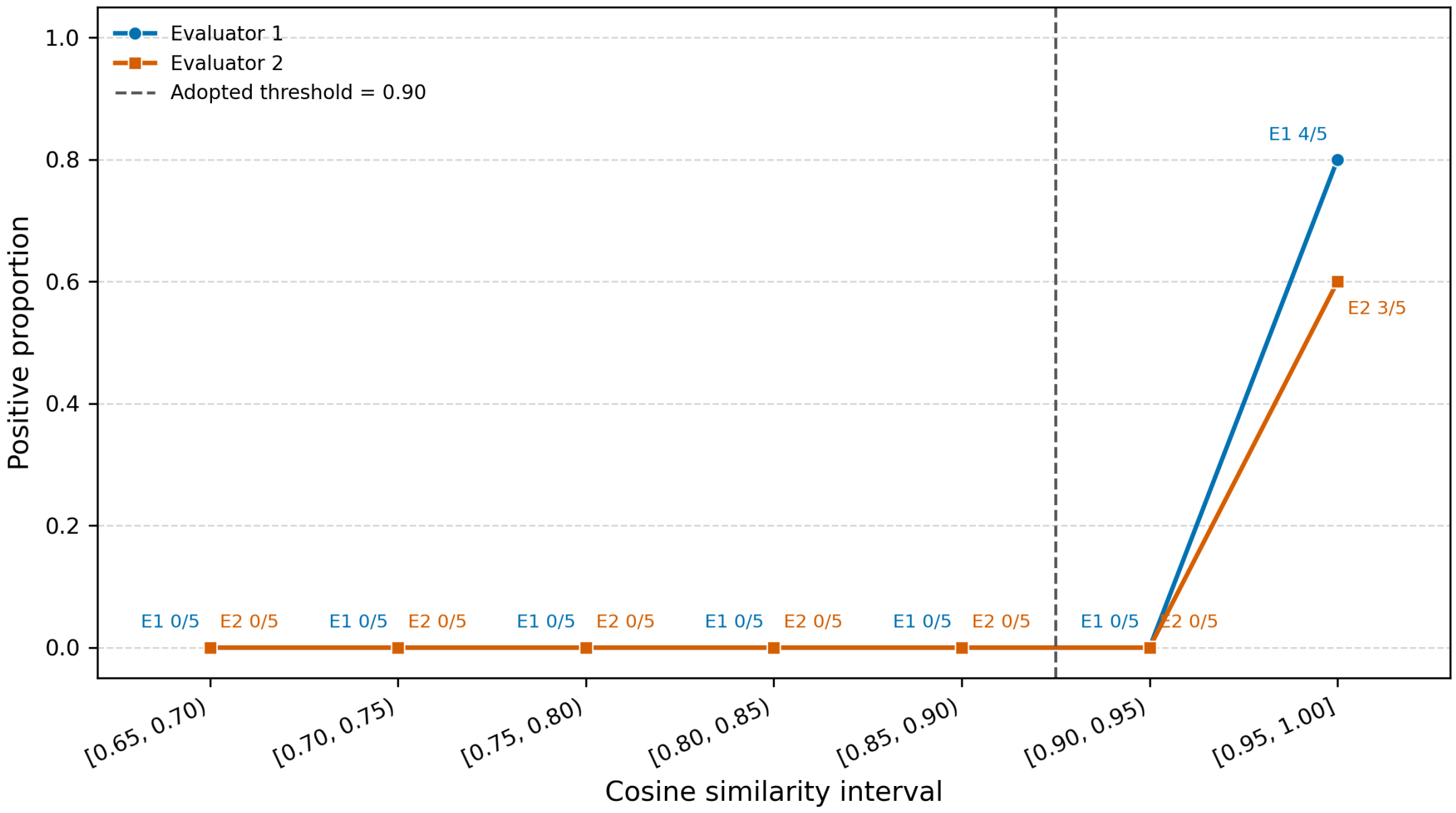

**Figure C1.** Human-judged topic overlap across cosine-similarity intervals.

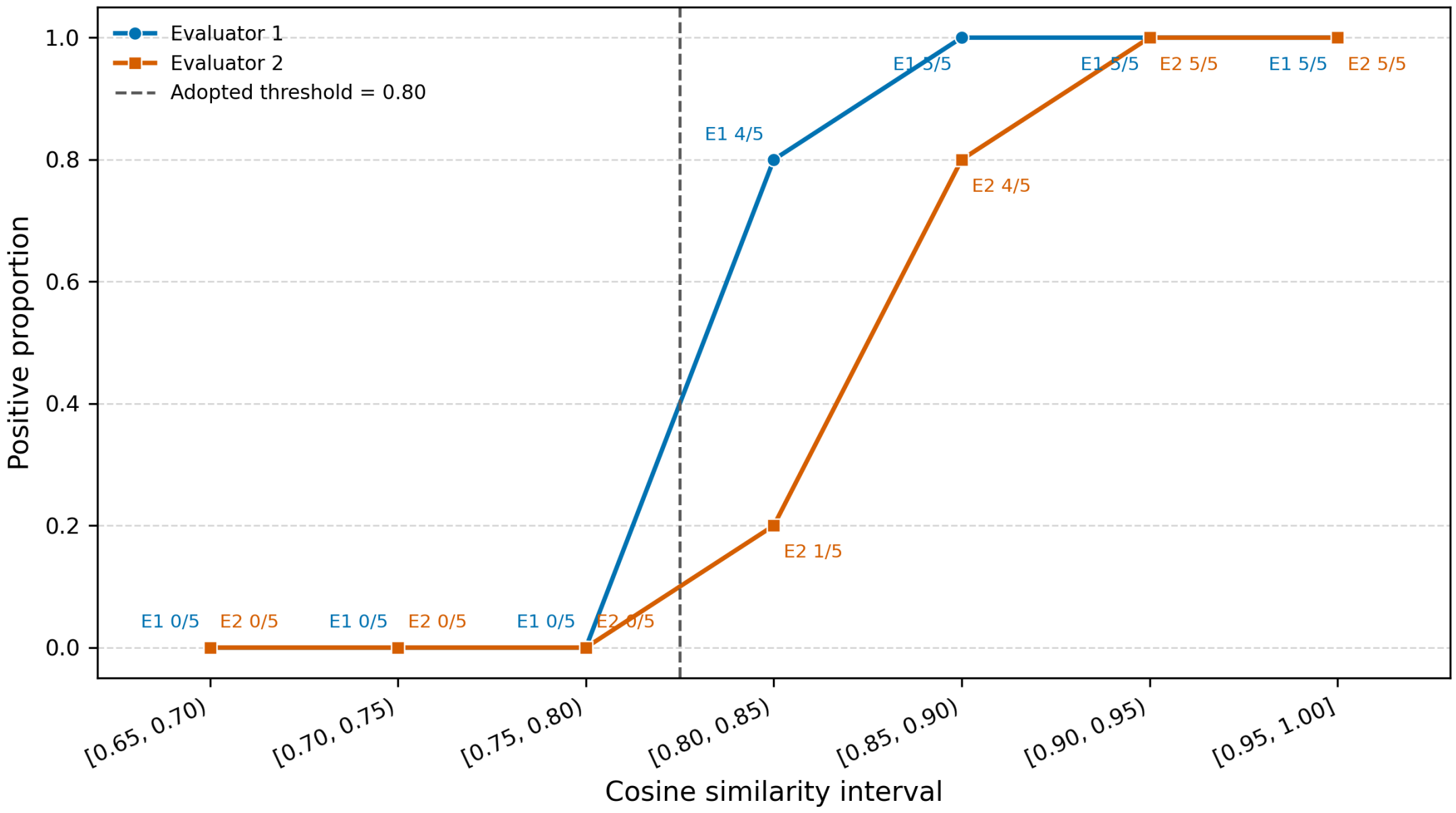

**Figure C2.** Human-judged reference relevance across cosine-similarity intervals.

# Appendix D

Prompt for topic description generation:

You are an expert in summarizing scientific literature. Below are the titles of 50 highly cited publications from the same research topic identified through semantic clustering. Provide a concise description (no more than 10 words) that captures the core research focus of this topic. The description does not need to cover all 50 titles. It should reflect the dominant theme shared by the majority.

Respond with the description only, no explanation.

Titles:
{titles}

# Appendix E

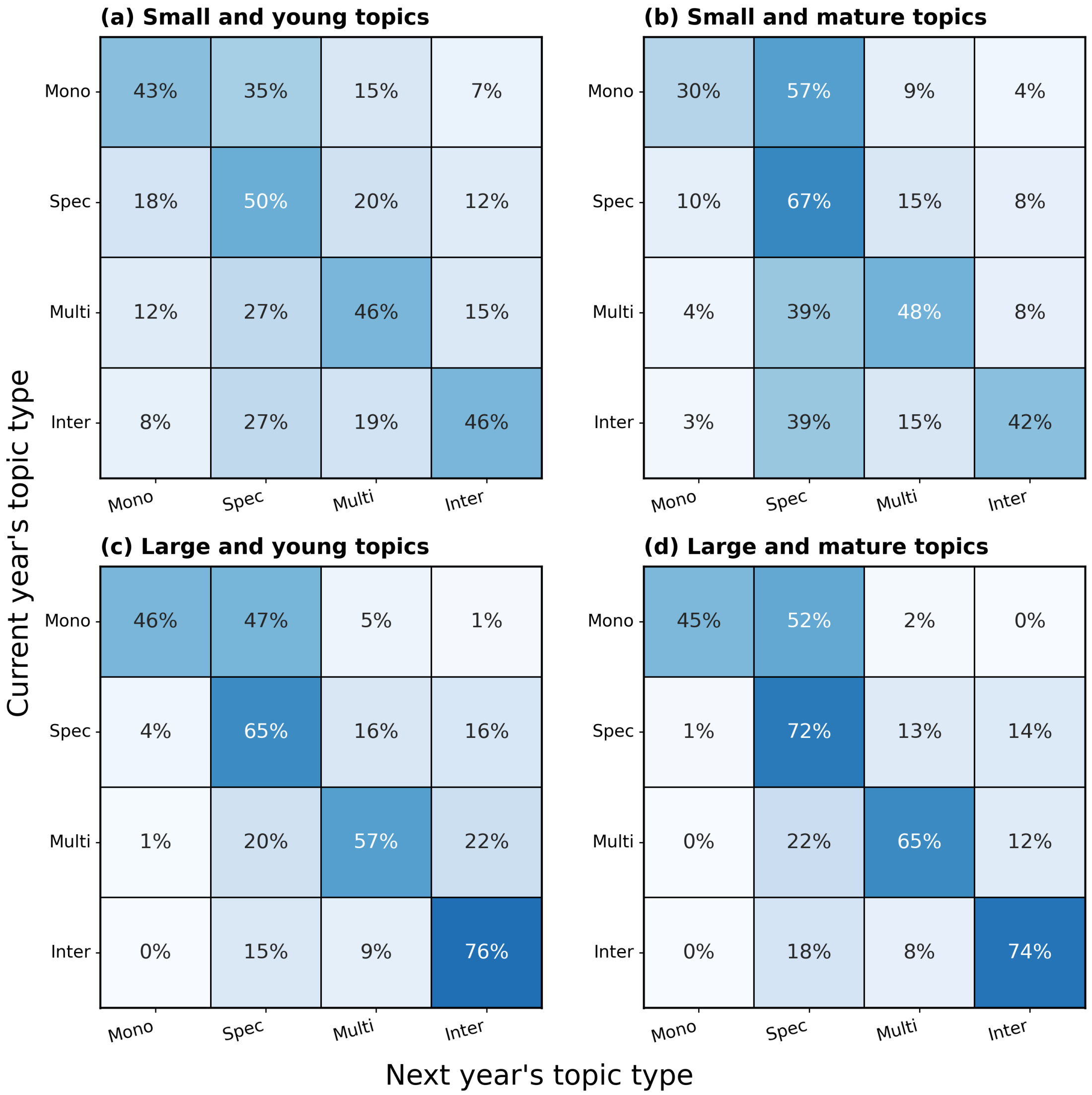

**Figure E1.** Transition matrices grouped by annual topic size (above/below median) and topic age (above/below median). Each panel shows the probability that a topic transitions between interdisciplinary types from year t to year t+1, calculated in the same manner as in Figure 16. Annual topic size is the number of publications in year t; topic age is the number of years since the topic's first appearance.

## Appendix F

**Table F1.** Associations of diversity and CCS with citation impact, novelty, and funding opportunity.

| Variables | Citation impact | Novelty | Funding opportunity |
| --- | --- | --- | --- |
| Diversity | −0.012*** | 32.370*** | −0.004*** |
| CCS | 0.024*** | 16.287*** | 0.024*** |
| Topic size | 0.051*** | −16.109*** | −0.001 |
| Paper age (mean) | −0.045*** | −1.435*** | −0.026*** |
| Main field FE | Yes | Yes | Yes |
| N | 101,022 | 100,884 | 101,022 |
| Adjusted $R^2$ | 0.343 | 0.157 | 0.359 |

Note: *** $p < .001$. Diversity and CCS are standardized (mean = 0, SD = 1). We measure citation impact as the log-transformed, field-year-normalized citation count averaged at the topic level. Novelty follows Uzzi et al. (2013) and is computed as -Atyp_10pct_Z from SciSciNet (Lin et al., 2023), where higher values indicate more atypical journal pair combinations in a publication’s reference list. Funding opportunity is the proportion of publications with a funding acknowledgment within each topic.